\documentclass[twocolumn]{aastex631}
\usepackage{amsmath}
\AtBeginDocument{\ifnumlines\else\fi}
\usepackage{mathrsfs}

\newcommand{\m}{\ensuremath{\mu}}
\usepackage{xspace}
\usepackage{needspace}
\newcommand{\jyus}{\ensuremath{\mathrm{Jy}\,\mu\mathrm{s}}\xspace}
\newcommand{\jyms}{\ensuremath{\mathrm{Jy\,ms}}}
\newcommand{\SN}{\ensuremath{\mathrm{S/N}}}
\newcommand{\Favg}{\ensuremath{\langle F\rangle}}

\begin{document}

\title{GREENBURST Single-Pulse Census of 87 Galactic Millisecond Pulsars}

\author[0000-0002-4222-5027]{S. Tabassum}
\affiliation{Department of Physics and Astronomy, West Virginia University, Morgantown, WV 26506-6315, USA}
\affiliation{Center for Gravitational Waves and Cosmology, Chestnut Ridge Building, Morgantown, WV 26505-6315, USA}

\author[0000-0003-1301-966X]{D. R. Lorimer}
\affiliation{Department of Physics and Astronomy, West Virginia University, Morgantown, WV 26506-6315, USA}
\affiliation{Center for Gravitational Waves and Cosmology, Chestnut Ridge Building, Morgantown, WV 26505-6315, USA}
\affiliation{National Centre for Radio Astrophysics, Tata Institute of Fundamental Research, Pune, 410007, India}

\author[0009-0003-7350-3194]{S. Paine}
\affiliation{Department of Physics and Astronomy, West Virginia University, Morgantown, WV 26506-6315, USA}
\affiliation{Center for Gravitational Waves and Cosmology, Chestnut Ridge Building, Morgantown, WV 26505-6315, USA}

\author[0000-0002-4219-6908]{G. M. Doskoch}
\affiliation{Department of Physics and Astronomy, West Virginia University, Morgantown, WV 26506-6315, USA}
\affiliation{Center for Gravitational Waves and Cosmology, Chestnut Ridge Building, Morgantown, WV 26505-6315, USA}

\author[0009-0008-6718-172X]{S. Sirota}
\affiliation{Department of Physics and Astronomy, West Virginia University, Morgantown, WV 26506-6315, USA}
\affiliation{Center for Gravitational Waves and Cosmology, Chestnut Ridge Building, Morgantown, WV 26505-6315, USA}

\author[0009-0005-8110-6062]{A. Stone}
\affiliation{Department of Physics and Astronomy, West Virginia University, Morgantown, WV 26506-6315, USA}
\affiliation{Center for Gravitational Waves and Cosmology, Chestnut Ridge Building, Morgantown, WV 26505-6315, USA}

\author[0000-0001-8432-5889]{K. Halley}
\affiliation{Department of Physics and Astronomy, West Virginia University, Morgantown, WV 26506-6315, USA}
\affiliation{Center for Gravitational Waves and Cosmology, Chestnut Ridge Building, Morgantown, WV 26505-6315, USA}

\author[0009-0009-5009-9612]{M. Flanagan}
\affiliation{Department of Physics and Astronomy, West Virginia University, Morgantown, WV 26506-6315, USA}
\affiliation{Center for Gravitational Waves and Cosmology, Chestnut Ridge Building, Morgantown, WV 26505-6315, USA}

\author[0000-0001-7697-7422]{M. A. McLaughlin}
\affiliation{Department of Physics and Astronomy, West Virginia University, Morgantown, WV 26506-6315, USA}
\affiliation{Center for Gravitational Waves and Cosmology, Chestnut Ridge Building, Morgantown, WV 26505-6315, USA}

\author[0000-0002-3354-3859]{J. W. Kania}
\affiliation{Research IT, University of Manchester, Manchester, M13 9PY, UK}

\author[0000-0003-0385-491X]{D. Agarwal}
\affiliation{Department of Physics and Astronomy, West Virginia University, Morgantown, WV 26506-6315, USA}
\affiliation{Center for Gravitational Waves and Cosmology, Chestnut Ridge Building, Morgantown, WV 26505-6315, USA}

\author[0000-0002-9507-6985]{M. P. Surnis}
\affiliation{Department of Physics, IISER Bhopal, Bhauri Bypass Road, Bhopal, 462066, India}

\begin{abstract}
We present results from a commensal single-pulse survey conducted with the Robert C. Byrd Green Bank Telescope using the GREENBURST system. Over seven years, GREENBURST observed 87 Galactic millisecond pulsars (MSPs) at L-band for a total time of 1700 hours. Single pulses were detected from four of these: PSRs~B1937+21, J1944+0907, J1918--0642 and J2214+3000. We also detect single pulses from PSR~J0737--3039A in the double pulsar system. For PSR~J2214+3000, this represents the first reported detection of a single pulse which we demonstrate could be a giant pulse. PSRs~J1944+0907 and J1918--0642 exhibit exceptionally bright pulses in a manner consistent with amplification expected by interstellar scintillation. For PSR~B1937+21, physical arguments confirm that the detected pulses are giant pulses. Their signal-to-noise distribution is equally well described by either a power law or a log-normal, with no evidence for high-energy flattening. For the remaining 83 MSPs, we place upper limits on the single-pulse emission rate above a minimum fluence and for 39 among them, we constrain the width of their intrinsic pulse-energy distributions. The low detection fraction underscores the rarity of detectable single-pulse emission among MSPs. Combined with the steep giant pulse energy distribution of PSR~B1937+21, our results place strong constraints on models linking giant pulse emitters to the broader fast radio burst population. We find that, even with optimistic assumptions, millisecond pulsars fall orders of magnitude below the rates and intensities required to account for any meaningful fraction of fast radio bursts.
\end{abstract}


\section{Introduction} \label{sec:intro}

The radio sky consists of a variety of sources associated with a range of different objects and processes. The most luminous events, with brightness temperatures ($T_{B}$) of up to $10^{38}$~K, come from sources capable of producing coherent radio emission. These sources include the Sun, pulsars, long period transients (LPTs) and fast radio bursts (FRBs). These sources emit coherent radio bursts over a wide range of durations, lasting nanoseconds in the case of some giant pulse (GP) emitting pulsars to a few tens of seconds in the case of some LPTs. FRBs lie in the middle of this range, emitting pulses with short durations of a few milliseconds with fluences of up to  $\sim10^{6}$ Jy~$\mu$s and forming a cosmological population \citep{Lorimer2007-ea, Thornton2013-lw}. Magnetars are currently among the leading contenders to explain the emission of these sources, but the situation is still far from settled  \citep{Zhang2023-sb, Lyubarsky2021-lq, Platts2019-cb}. GPs from pulsars have been proposed as another viable alternative \citep{Cordes2016-mk}. In this paper, we explore this connection by studying in detail GPs from Galactic millisecond pulsars (MSPs) using the GREENBURST system designed to improve our understanding of FRBs.

GREENBURST \citep{Surnis2019-ch,Agarwal2020-at} uses the Robert C. Byrd Green Bank Telescope (GBT) to conduct a commensal survey at L-band (1.4~GHz). It forfeits the choice of where to point in favor of the ability to always observe when the L-band receiver is illuminating some part of the dish. A copy of the recorded data is searched by GREENBURST for radio pulses. We detail this process in Section~\ref{sec:obs}. The end product of this pipeline is a set of diagnostic plots of the detected pulses. Even though the primary goal of GREENBURST is to discover new FRBs, its data products can be used for other scientific purposes. Since the GBT is used extensively for pulsar science, GREENBURST has detected over 16,000 single pulses (SPs) from pulsars over the 7 years of its operation to date \citep{Kania2026-nz} and has recently been used to carry out a search for FRBs associated with elliptical galaxies \citep{Paine2026-vm}. While the majority of these pulses are from a handful of canonical pulsars (CPs; spin period, $P > 0.03$\,s), a small minority come from millisecond pulsars (MSPs; $P < 0.03$\,s and without a neutron star companion) and are the focus of this paper.

SPs from MSPs, along with their integrated profiles, are observed to be less bright than those from CPs \citep{Edwards2003-as}. This makes them harder to detect and study, and consequently they warrant special attention whenever they are detected. MSPs are most useful due to their rotational stability, allowing their use as astrophysical clocks to test theories of gravity and ultra-dense matter  \citep[see, e.g.,][]{Fonseca2019-ov}, along with the detection of low-frequency gravitational waves \citep{Agazie2023-hg, Zic2023-mc, EPTA-Collaboration-and-InPTA-Collaboration2023-vm}. However, their single-pulse emission is highly variable \citep{Palliyaguru2023-dj}. PSR~B1937+21, the first MSP to be discovered \citep{Backer1982-uq} with $P=1.56$~ms, has been shown to emit GPs: SPs that have intensities multiple orders of magnitude higher than regular pulses and widths on the order of $\mu$s \citep{McKee2018-sb}. PSR~B1957+20 ($P=1.61$ ms), the first black-widow binary discovered \citep{Fruchter1988-rn}, exhibits both GPs and mode changing between a high and low mode on a timescale of 1.7~s \citep{Mahajan2018-ft}. 

While past studies of SPs usually focus on specific MSPs, some population-scale studies exist. \citet{Edwards2003-as} studied the intensity variations across pulse period for 11 MSPs. Due to lack of sensitivity, they did not detect any SPs but relied on large number statistics to measure quantities such as the modulation index of the observed intensity distribution, which revealed pulse-to-pulse variation for 6 MSPs. The limitations of their method can be seen by its incorrect classification of PSR~B1937+21 single-pulse emission as not variable, supporting similar conclusions by other works at that time \citep{Jenet2004-et}. \citet{Knight2006-rc} searched four MSPs for microsecond-wide pulses and detected GPs from PSRs~J0218+4232 and B1957+20. \citet{Shannon2014-zv} observed 22 MSPs over multiple epochs to quantify the noise contribution to pulsar timing due to pulse jitter (defined as stochastic shape and phase variability of SPs). They detected SPs from only seven of the MSPs. For these, they were able to show pulse jitter to be the limiting factor in timing precision. Furthermore, they showed that six of the seven MSPs had single-pulse fluence distributions best described by a log-normal (LN) and the remaining one preferred a Gaussian distribution. 

A similar study was carried out by \cite{Parthasarathy2021-si} using the more sensitive MeerKAT telescope and a larger  sample of 29 MSPs. While they were able to place limits on jitter for 15 MSPs, SPs were only detected from eight of those. They studied variability and fluence distributions of the single-pulse dataset which allowed them to discover the first example of pulse nulling (i.e.~the sporadic discontinuation in periodic emission lasting several spin periods and sometimes even longer) in an MSP. PSR~J1909--3744 showed nulling and was one of three MSPs which were shown to prefer a Gaussian distribution of fluence. The remaining five MSPs showed LN distributions, as expected for SPs \citep{Lundgren1995-sw}. The most recent study of MSP SPs was done using the Five-hundred-meter Aperture Spherical radio Telescope \citep[FAST;][]{Wang2024-sr}. In their study of 12 MSPs, 10 of them showed periodic modulations in pulse intensity, with periods of $\sim$2--128 pulse periods ($\sim$6--665~ms). The quoted uncertainties, typically $\sim$0.1 pulse periods, understate how imprecisely these periods are defined. For 7 of the 10 pulsars, the modulation is only quasi-periodic and hence its period varies. They also reported evidence for periodic mode-changing and GPs in PSR~J0030+0451.

An extensive study considering a large ($>50$) number of MSPs has, to our knowledge, not been conducted so far. This motivates the current study where we use GREENBURST observations taken over a 7-year baseline to search for SPs from 87 Galactic MSPs, with a median time per source of 23.5 hours. We discuss the details of this dataset, along with its implications, in Section~\ref{sec:results}. SPs were detected from four MSPs. For one of these, PSR~J2214+3000, single-pulse detection has not been reported before. For another, PSR~J1944+0907, exceptionally bright pulses  are observed. The details of these MSPs and their single-pulse emission are discussed in Section~\ref{sec:disc}. In Section \ref{sec:dns}, we also discuss SPs detected from the double neutron star (DNS) binary pulsar J0737--3039A, along with limits placed on single-pulse emission from two other Galactic DNS binaries with $P<30$~ms. In Section~\ref{sec:frb}, we discuss the implications of our work on the possible connection between FRBs and GPs. We conclude by summarizing our results and contrasting MSP single-pulse emission with the broader radio sky, in Section~\ref{sec:conc}.

\section{Observations} \label{sec:obs}

The GREENBURST backend consists of three main systems: the front-end tap at the L-band receiver, the signal processing unit and the FRB search machine. The details of the full system, operations and analysis can be found in \citet{Surnis2019-ch}, \citet{Agarwal2020-at} and \citet{Kania2026-nz}. We provide a summary below. 

The analog signal is digitized with 8-bit precision and then sampled every 0.52~ns in the 960–1920~MHz band. This 960~MHz band is channelized using a polyphase filterbank into 4096 sub-bands. Finally, each sub-band is power detected and integrated every 256~$\mu$s to produce a spectrum. These spectra are saved as filterbank files every 8.4 minutes. In parallel to this initial processing, the metadata about the observational setup of the telescope are also transferred to the GREENBURST backend and stored separately every second. 

After checking data validity, mitigation of radio-frequency interference (RFI) is carried out. Until June 2023, this was done sequentially by integrating time samples to form a bandpass, smoothing the bandpass using a Savitzky–Golay filter, subtracting the smoothed signal from the original and masking any channels that had an absolute difference greater than five counts. This usually reduced the bandwidth to $\sim$760~MHz \citep{Agarwal2020-at}. Since then, the bandpass flagging has been replaced by the \textsc{jess} Gaussianity filter \citep{Kania2026-gk}. It calculates the Jarque--Bera Gaussianity statistic over blocks of 4096 samples (1.05~s) and flags data whose calculated statistic is a $4\sigma$ outlier. It also flags any channels with mean, calculated over a 4.2~s window, that is $4\sigma$ from the mean in other channels. In both of these tests, the $\sigma$ is estimated using the inter-quartile range. Finally, broadband RFI is removed using the weighted zero-DM filter of \citet{Lazarus2015-am}. An analog notch filter blocking frequencies between 1.25--1.35 GHz is also sometimes in place \citep{Agarwal2020-at}. This updated RFI mitigation scheme results in 22--24\% of the data being flagged. 

The resulting data are then passed to \textsc{Heimdall}\footnote{https://sourceforge.net/projects/heimdall-astro/} to be de-dispersed and searched for pulses \citep{Barsdell2024-kk}. De-dispersion is done for dispersion measures (DMs) in the interval [10, 10000]~pc~cm$^{-3}$. The search of the de-dispersed time series for SPs is carried out using a matched filter algorithm with varying boxcar widths to find pulses with a signal-to-noise ratio (S/N) greater than 6, the default threshold for \textsc{Heimdall}. \textsc{Heimdall} carries out median subtraction to baseline the data every 2\,s before performing boxcar filtering. \SN{} is then defined as the boxcar peak divided by the standard deviation of the local time series. Until September 2025, the maximum boxcar width searched was 32.8~ms and has since been raised to 1.05~s. The default \textsc{Heimdall} RFI mitigation has been turned off since implementation of \textsc{jess} in June 2023. The pipeline then drops candidate pulses with \SN{} less than 8 or DM less than 20~pc~cm$^{-3}$ and saves each remaining candidate to an HDF5 file containing its flux, spectrum and DM time series. Finally, a deep-learning based classifier called \textsc{FETCH} is applied to the candidates \citep{Agarwal2020-ef}. This classifier further filters out pulses due to RFI. For candidates that pass this filter, a graphical image is saved that shows the three time series, the metadata from the telescope and any known pulsars (with their DMs) within $1^\circ$ of the pointing. All saved candidate images are continuously shared with the collaboration as Slack message alerts in real time. 

To get a census of SPs from a sample of pulsars, the first step is to tabulate the pulsars that have been observed by GREENBURST. This can be done using the metadata database that contains the pointing\footnote{The direction GBT was pointed at for every integration done using the L-band receiver.} information for the GBT.  First, we obtain a list of MSPs from the ATNF catalog\footnote{\url{https://www.atnf.csiro.au/research/pulsar/psrcat}} (v2.9.0) \citep{Manchester2005-vc}, which we query using \textsc{psrqpy} \citep{Pitkin2018-vr}. For each recorded pointing, we check if there was an MSP from the catalog within the L-band beam of the GBT by assuming the beam to be a circle of radius 4.5 arcmin (the full width at half maximum for the GBT L-band beam is approximately 9 arcmin). We count an MSP as observed if it was within the beam for at least 120~s. All the  observation durations of an MSP are then added to obtain the total time it was observed. The data considered in this paper span more than seven years from 03/14/2019 till 11/27/2026, for a cumulative 1700~hr. 

An examination of the GREENBURST pipeline revealed a software issue in the data-validity filtering procedure that could sometimes cause all candidates from a filterbank file to be discarded if any part of the file was flagged invalid. Data are flagged invalid when the turret is unlocked, the receiver boom is extended, the turret is at an unfavorable angle (between $110^\circ$--$250^\circ$), the telescope is in maintenance mode, or the observer has disabled permission for commensal data acquisition. An analysis of the GREENBURST database indicates that approximately 1.8\% of the recorded valid observing exposure may have been affected. Since the vast majority of these exposure losses are concentrated around transitions in telescope operating conditions, their impact is not necessarily uniform across individual MSPs. Therefore, we report and use the original recorded observing times and treat the estimated 1.8\% exposure loss as a systematic uncertainty in the observing exposure. Applying a uniform 1.8\% reduction to the observing exposures does not impact our conclusions. The observed SP counts and pulse-energy distributions are left unchanged.

For all  MSPs, a rate limit is calculated assuming no pulses were detected and that pulse detection is a Poisson process. We further choose to omit globular cluster MSPs from this analysis, as the focus of this work is a population-wide study of Galactic MSPs. We present rate limits for the remaining 87 MSPs in Table~\ref{tab:table}. Out of the 87 MSPs, 4 have pulses detected from them, which is why their limits are replaced by an empirical estimate. Also included in Table~\ref{tab:table} for each pulsar are its period ($P$), DM, width at 50\% of the peak (represented as $W_{50}$) of its pulse profile, magnetic field at the light cylinder ($B_{\rm LC}$), average fluence per rotation ($\langle F\rangle = S_{1400}P$, where $S_{1400}$ is the mean flux density at 1400~MHz), total time observed ($T_{\rm obs}$), number of days observed ($N_{\rm days}$), the minimum detectable one-sample fluence at its position in the sky ($F_{\rm lim}$), the pulse rate ($R_{\rm UL}$) and the ratio of the one-sample fluence limit to the average fluence per rotation ($g= F_{\rm lim}/\langle F\rangle$). The $B_{\rm LC}$ values reported for MSPs use the Shklovskii-corrected period derivative ($\dot P$) only when a proper motion and a DM-independent distance are available. Otherwise, the observed $\dot P$ is used and the $B_{\rm LC}$ is an upper limit. Sensitivity is characterized in terms of fluence rather than peak flux density; the reasoning and limits are discussed in Section~\ref{sec:results}. 

There are three DNS binaries that were also observed by GREENBURST and passed the period cut we applied. They are not MSPs according to our definition so we exclude them from the MSP sample considered. We discuss them separately in Section~\ref{sec:dns} because we have detected 20 pulses from PSR~J0737--3039A. Moreover, 141\,hr of time, which is the second longest exposure in our sample, was spent on PSR~J1757--1854 without any SP detection.   

\section{Results} \label{sec:results}

The regular monitoring of pulsars by GREENBURST has resulted in 87 Galactic MSPs being observed for at least 2\,min. Fig.~\ref{fig:hist-tobs} shows the histogram and cumulative distribution function (CDF) of the total time observed for these MSPs. We characterize sensitivity in terms of fluence rather than peak flux density. For pulses that are narrower than one time sample ($t_{\rm samp}=256\,\mu$s), the \SN{} at a given fluence is independent of pulse width $W$, whereas the peak flux density needed for detection scales as $W^{-1}$. We therefore compute $F_{\rm lim}$, the fluence at which a pulse reaches an \SN{} of 8, assuming a pulse width of one sample. According to the radiometer equation \citep[e.g.,][]{Cordes2003-de}, the noise in one sample
\begin{equation}
    \sigma = \frac{T_{\rm sys}}{G \sqrt{n_{\rm p}\,B\,t_{\rm samp}}},
\label{eq:radiometer}    
\end{equation}
where $T_{\rm sys} = T_{\rm rec} + T_{\rm sky}$ is the system temperature, $G = 2$~K~Jy$^{-1}$ is the gain, $n_{\rm p}=2$ is the number of polarizations and $B=760$~MHz is the usable bandwidth\footnote{The same bandwidth is used for all observations. \textsc{jess} flags 22--24\% of the data, leaving $\sim$730--750~MHz usable bandwidth if we assume the flagged percentage is lost bandwidth. Since $\sigma \propto B^{-1/2}$, using 760~MHz underestimates $\sigma$ by at most 2\%, well within other uncertainties.}. We use $T_{\rm rec} = 19.5$~K as the receiver temperature which includes the contribution from spillover, atmosphere and cosmic microwave background. $T_{\rm sky}$ in the direction of each pulsar is estimated using the Global Sky Model of \citet{de-Oliveira-Costa2008-pw} averaged over the full 960--1920~MHz band, as implemented in \textsc{PyGDSM} \citep{2016ascl.soft03013P}. Excluding channels flagged for RFI, which vary between observations, has a negligible impact on the estimated $T_{\rm sky}$. $\sigma$ differs between pulsars only due to differing $T_{\rm sky}$. $F_{\rm lim}$ is then calculated as $F_{\rm lim} = 8\,\sigma t_{\rm samp}$. This represents the minimum fluence needed for detection; pulses straddling two samples require up to $\sqrt{2}$ times more fluence, because a one-sample boxcar then contains only half of the fluence, while a two-sample boxcar contains all of it but also $\sqrt{2}$ times the noise. More generally, a pulse recovered by \textsc{Heimdall} with a boxcar of $n$ samples is detected only if its total fluence satisfies,
\begin{equation}
F_n \ge F_{\rm lim}\,\sqrt{n}.
\label{eq:fn}
\end{equation}
Dispersion smearing spreads most of the pulses we detect over two or more samples (Section~\ref{sec:1937}), so $F_{\rm lim}$ is a lower limit. The full-width-at-half-maximum, $W_{50}$, from the ATNF catalog is an indicator for how reliable this limit is for each pulsar, which is why it is listed in Table~\ref{tab:table}. We measure the total fluence of each detected pulse as $F_n = s\,\sigma t_{\rm samp}\,n^{1/2}$, where $s$ is the \SN{} reported by \textsc{Heimdall} and $\sigma$ is from Eq.~\ref{eq:radiometer}. This is exact for a pulse that lies entirely within its boxcar. For a pulse that extends beyond its boxcar, the fluence is underestimated by up to a factor of $\sqrt{2}$ for a top-hat pulse recovered with $n \ge 2$.

For the 4 MSPs where we detected SPs, and for PSR~J0737--3039A, we present the number of pulses detected and the fraction of observing days when they were detected in Table~\ref{tab:detects}. The fluence distributions for pulsars with at least 20 pulses are shown in Fig.~\ref{fig:hist-flux}. For PSRs~J1944+0907 and J0737--3039A, the sample size is too small for the shape of the distribution to be meaningful and we show them to compare their range of fluences with that of PSR~B1937+21. These distributions are also incomplete at low fluences due to several factors. Pulses that straddle two samples, or those that do not match a \textsc{Heimdall} boxcar in length or position, lose \SN{} \citep{Adamek2020-bh}. This loss becomes more significant closer to the sensitivity limit since such a loss could result in a pulse not being detected. Furthermore, the fluence needed for detection increases with the width of a pulse (Eq.~\ref{eq:fn}). Most of our pulses were recovered with $n = 2$ or $n = 4$, for which Eq.~\ref{eq:fn} gives limits of $\sqrt{2}\,F_{\rm lim}$ and $2F_{\rm lim}$. Between these two values only pulses with $n = 2$ can be detected, so each sample is incomplete up to at least $2F_{\rm lim}$, rather than ending at a single sharp cutoff. Conversely, radiometer noise or RFI could sometimes add to a pulse in a manner to bring it above the sensitivity limit.

For each pulsar with no SPs detected, we place an upper limit on the rate of detectable pulses as follows. A pulsar observed for total time $T_{\rm obs}$ completes $N_{\rm rot} = T_{\rm obs}/P$ rotations. Treating each rotation as an independent Bernoulli trial with success probability $p$, where success means a pulse exceeds the detection limit, the probability of observing no pulses is $(1-p)^{N_{\rm rot}} \simeq e^{-N_{\rm rot}\,p}$. Setting this equal to $1-\mathrm{CL}$ and solving, a non-detection implies, at confidence level CL,
\begin{equation}
N_{\rm rot}\,p < \lambda \equiv -\ln(1-\mathrm{CL}),
\label{eq:ratelimit}
\end{equation}
where $\lambda = 3.0$ for $\mathrm{CL} = 95\%$. This gives an upper limit on the pulse rate,
\begin{equation}
R_{\rm UL} = \frac{\lambda}{T_{\rm obs}},
\label{eq:r_ul}
\end{equation}
and on the per-rotation probability of producing a detectable pulse,
\begin{equation}
p_0 = \frac{\lambda}{N_{\rm rot}}.
\label{eq:p_0}
\end{equation}
Both limits apply to pulses that exceed the detection limit, i.e. to pulses with fluence exceeding $F_{\rm lim}$ if they fall within one sample, and $F_{\rm lim}\,\sqrt{n}$ if they are spread over $n$ samples (Eq.~\ref{eq:fn}). When $p$ varies across days observed, these limits constrain its observation-weighted average. These limits make no assumption about the nature of the underlying emission mechanism.

\begin{deluxetable}{lcc}
\tablecaption{GREENBURST single-pulse detection statistics
\label{tab:detects}}
\tablehead{
    \colhead{Pulsar} &
    \colhead{Number of pulses} &
    \colhead{Detection fraction}
}
\startdata
B1937+21       & 234 & 0.67 \\
J1944+0907     &  24 & 0.06 \\
J1918$-$0642   &   6 & 0.05 \\
J2214+3000     &   1 & 0.02 \\
J0737$-$3039A &  20 & 0.50 \\
\enddata
\end{deluxetable}

\begin{figure*}[ht!]
\plotone{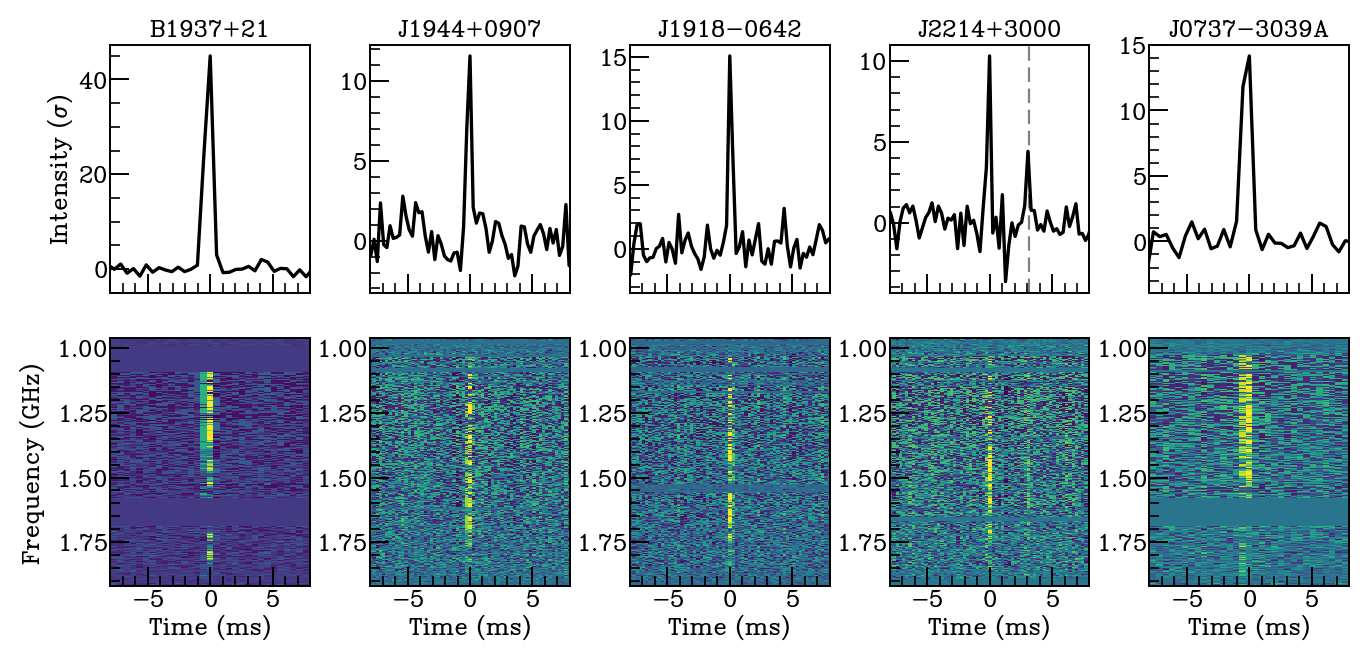}
\caption{The brightest SP detected from each of the four MSPs and the double pulsar J0737--3039A is shown. The upper panel shows the flux time series  and the lower panel shows the frequency-time waterfall plots. A vertical dashed line is placed to highlight the second pulse seen a pulsar period away for PSR~J2214+3000.
\label{fig:pulses}}
\end{figure*}

\begin{figure}[ht!]
\plotone{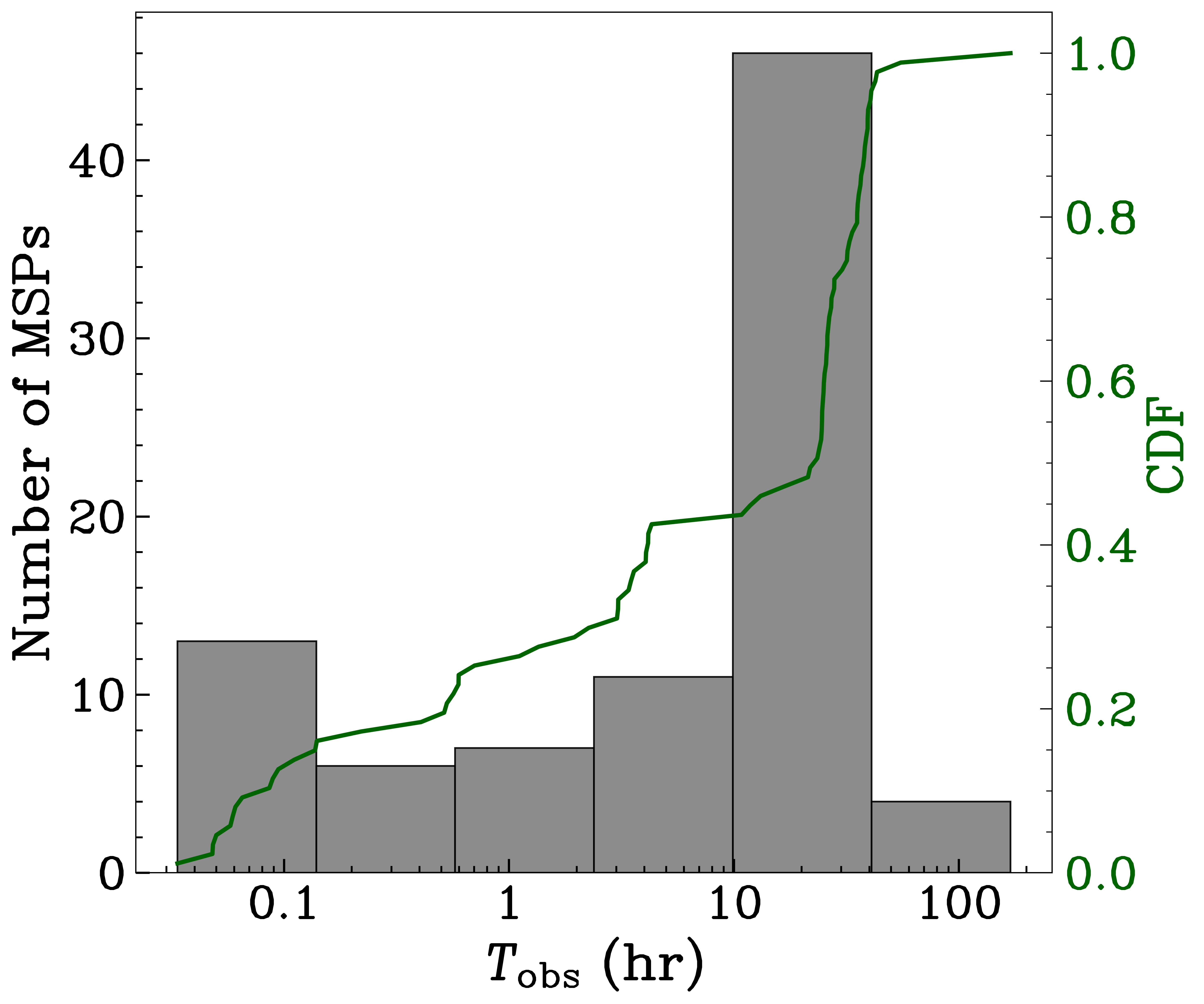}
\caption{Histogram and CDF of total time observed for MSPs visible to GREENBURST.
\label{fig:hist-tobs}}
\end{figure}

\begin{figure*}[ht!]
\plotone{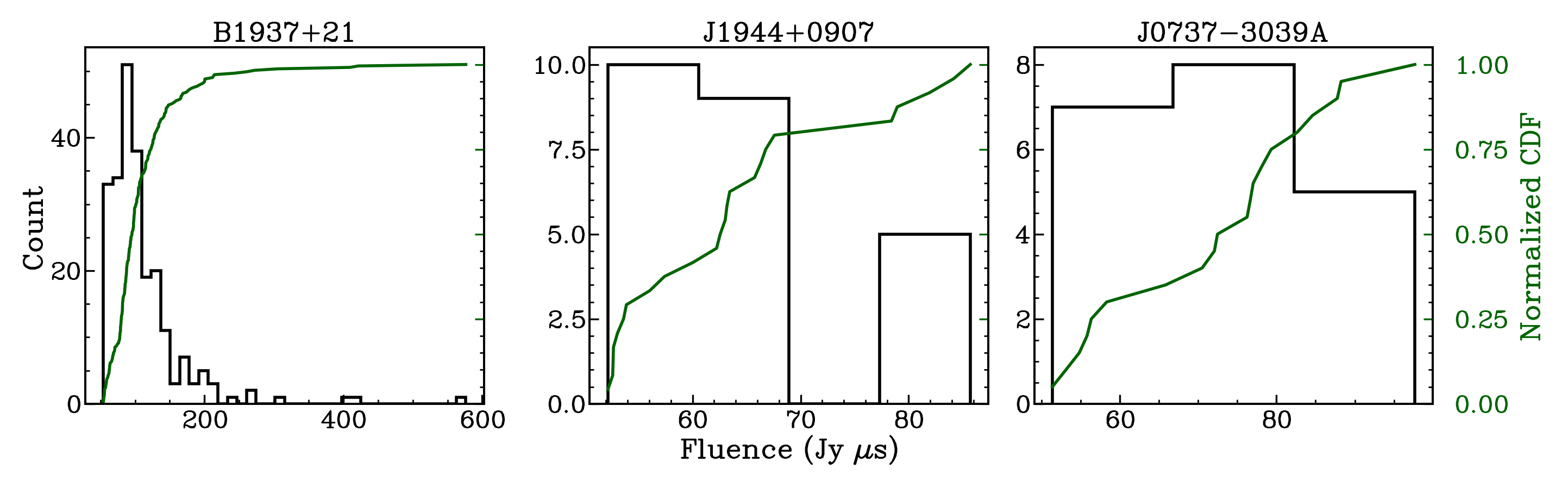}
\caption{Histograms and CDFs of fluence for PSRs~B1937+21, J1944+0907 and J0737--3039A.
\label{fig:hist-flux}}
\end{figure*}

\section{Discussion} \label{sec:disc}

Over a span of seven years, GREENBURST monitoring of 87 Galactic MSPs has yielded SP detections from only four. The median observing time was $\sim23.5$\,hr per MSP, with an interquartile range of 1--32\,hr. Among the detected sources, PSR~J2214+3000 is identified as an SP-emitting MSP for the first time. We examine each of these four sources to explore their distinct characteristics across multiple contexts: as standard MSPs, as rare single-pulse emitters, and as potential sources of GPs. For the undetected MSPs, we explore what their silence can teach us. 

The distinctive properties of GPs are high fluence, small duration (ns--$\mu$s), a narrow range in rotational phase and a power law (PL) distribution of fluence. All of these properties were exhibited by PSR~B1937+21, the first MSP discovered to emit GPs \citep{Cognard-1996-id}. The paucity of GP emitting pulsars, along with the aforementioned features, suggests that the processes responsible for GP emission are distinct from those responsible for the regular single-pulse emission \citep{Romani2001-go, Knight2006-rc, McKee2018-sb}.  However, the observed fluence distribution may be influenced by factors such as scintillation, non-Gaussian noise, broadband flux variations, the time resolution of the observing instrument and the method used for flux calibration \citep{Bilous2022-nh}. These effects can be difficult to account for, making it hard to retrieve the intrinsic pulse-energy distribution needed to infer the physical mechanism of emission. \citet{Bilous2022-nh} estimate the impact of such factors on the single-pulse energy distributions of PSR~B0950+08 from multiple studies at similar frequencies by normalizing each distribution by the mean fluence from that study. They find that the fluence exceeded by a given number of pulses differs by up to $\sim$25\% between different studies. For GPs from the Crab and PSR~B1937+21, the same discrepancy can be factors of a few to orders of magnitude even though the power law indices for the distributions remain similar. According to \citet{Bilous2022-nh}, scintillation cannot explain these discrepancies by itself. Systematic differences in calibration methods and intrinsic variability might also be responsible.

Even with the assumption that the aforementioned factors are negligible, there is another reason for caution. In the case of PSR~B1937+21, by calculating the modulation index of the emission and noting that it is consistent with their estimate of perturbations due to the interstellar medium, \citet{Jenet2001-ow} showed that the normal single-pulse emission is stable, i.e., it shows no detectable intrinsic variations in pulse intensity and shape across rotations. This is in contrast to the GP emission from this pulsar which is known to be variable \citep[see, e.g.,][]{McKee2018-sb} and supports the hypothesis that GPs have a distinct emission mechanism. More recently, \citet{Mahajan2024-ze} reported the detection of giant micropulses (GMPs) from PSR~B1937+21. These pulses have widths of $\sim 1~\mu$s and fluences at 327 MHz ranging between 35 \jyus(their detection threshold) and 160 \jyus, or 10--46\% of the average fluence of the main pulse. GMPs also occur over a broad phase-range coincident with the normal pulsed emission. This is in stark contrast to GPs which occur over a narrow phase-range trailing the regular pulses \citep{Cognard-1996-id}. \cite{Mahajan2024-ze} suggest that since GMPs have widths of $\sim$1~$\mu$s, their non-detection at 430~MHz and 1410~MHz by \cite{Jenet2001-ow} and \citet{Jenet2004-et}, respectively, was due to scatter-broadening. However, scattering is negligible at L-band and \citet{Jenet2004-et} used a sampling time resolution of 100~ns, even though they measured modulation index using bins of 3.3~$\mu$s. GMPs' rarity can explain their non-detection. They occur only once every $\sim$5000 rotations and the metric for variability used by \citet{Jenet2004-et}, modulation index, is insensitive at that scale \citep{Mahajan2024-ze}. Furthermore, GMPs contain intrinsic variability with timescales of 10--20~ns, similar to GPs (see Fig.~5 in \citealt{Mahajan2024-ze}). Pulse jitter has also been measured for PSR~B1937+21 in timing observations \citep{Lam2019-at}. This is why it is important to note that, in addition to the intrinsic emission process(es), single-pulse variability depends strongly on instrumental resolution and the method being used to estimate variability.

\subsection{PSR~B1937+21}
\label{sec:1937}

This MSP was observed for 55.2 hr during which 234 pulses were detected by GREENBURST. \cite{Kania2026-nz} list 33 PSR~B1937+21 pulses detected from 21 epochs up until July 2024. Our sample is larger because it includes more epochs and properly accounts for pulses not identified by \citet{Kania2026-nz}. We can see in Fig.~\ref{fig:hist-flux} that the fluence distribution has a sharp rise to a high peak followed by a long tail. The brightest pulse had a fluence of $\sim$576~\jyus, the weakest pulse was at $\sim$54~\jyus and a majority of the pulses had a fluence of $\sim$96~\jyus. As discussed in Section~\ref{sec:results}, for a one-sample wide pulse, $F_{\rm lim}$ is the fluence needed to register \SN{}~$=8$ and Eq.~\ref{eq:fn} shows this limit increases with the width of a pulse. 

The detected SPs have variable widths. \textsc{Heimdall} reported 61 of them with $n = 2$, 171 with $n = 4$ and two, one of which is severely impacted by RFI, with $n = 8$. These widths do not represent intrinsic pulse width due to the coarse sampling time of our instrument. \cite{McKee2018-sb} report detecting GPs from PSR~B1937+21 with widths $\lesssim 1\,\mu$s at 1.4\,GHz. They suggest scattering could have only broadened the GPs by $\sim 0.13\,\mu$s. These widths are significantly shorter than our sampling time of 256\,$\mu$s. At the DM of PSR~B1937+21, dispersion smears a pulse by up to 156\,$\mu$s at the lower end of the band. Moreover, \textsc{Heimdall} de-disperses using trial DM steps of 0.296\,pc\,cm$^{-3}$. A pulse detected at a trial DM that is $\delta{\rm DM}$ apart from the true DM has residual dispersion of $4.15\,{\rm ms}\;\delta{\rm DM}\,(\nu_{\rm b}^{-2} - \nu_{\rm t}^{-2})$ across the band, where $\nu_{\rm b}$ and $\nu_{\rm t}$ are the bottom and top edges of the band in GHz, respectively. From the 234 pulses detected by GREENBURST, 202 are found at one of two trial DMs: 70.950 and 71.246\,pc\,cm$^{-3}$. These DMs differ from PSR~B1937+21's cataloged DM of 71.015\,pc\,cm$^{-3}$ by 0.065 and 0.231\,pc\,cm$^{-3}$ on each side \citep{Manchester2005-vc}. Across the 0.96--1.92\,GHz band, these offsets smear pulses by 0.22 ($\sim$ 1 sample) and 0.78\,ms ($\sim$ 3 samples) respectively. Since dispersion scales as $\nu^{-2}$, most of the smearing happens near the bottom of the band. Combined with the coarse sampling, this results in pulses smeared by two to four samples, irrespective of their intrinsic widths. The remaining 32 pulses were detected at trial DMs 0.36--0.82\,pc\,cm$^{-3}$ away from the cataloged DM, resulting in a smearing of 5--11 samples across the band. One of the two pulses with $n = 8$ is among such pulses with its trial DM 0.36\,pc\,cm$^{-3}$ away from the cataloged DM. 

We know according to Eq.~\ref{eq:fn} that the fluence detection limit is dependent on the width of the pulse. Therefore, a pulse with a width of $n=2$ needs a fluence of at least $\sim$54\,\jyus and with $n=4$, it would need at least $\sim$76\,\jyus. For pulses with fluence between these two values, we would detect only the ones with a width of $n=2$ and miss the ones with $n=4$. Therefore the faint end of the $F_n$ distribution is not a good representation of the intrinsic fluence distribution. A fluence-complete distribution would then need to be defined by the limit for the widest pulses \citep[see Section 4.1 of][for a critique of fluence completeness]{James2019-fa}. We avoid this complication by using the \textsc{Heimdall} reported \SN{} of pulses to study their intrinsic energy distribution.  \citet{James2019-fa} caution against measuring \SN{} by pulse-shaped filters in post processing. Such a measurement would result in higher \SN{} for detected pulses and shift their resulting distribution. A consequence would be an artificial gap at the start of the \SN{} distribution. This is also why we do not use fluences measured after detection, such as $F_{n}$.

\begin{figure*}[t!]
\plotone{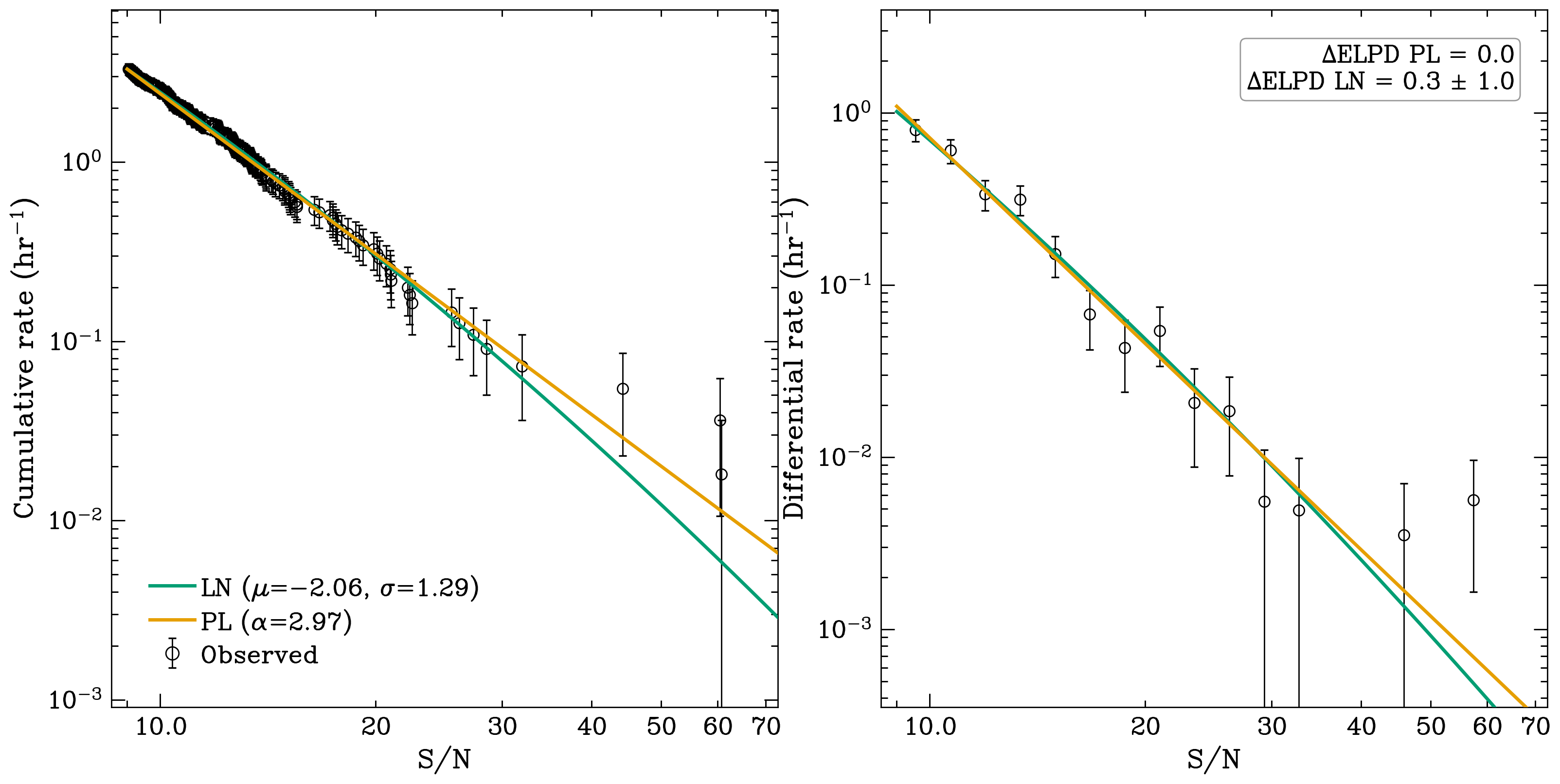}
\caption{Single-pulse S/N distribution for PSR~B1937+21. The left panel shows the cumulative rate of pulses above a given S/N. The right panel shows the differential rate per unit S/N. Error bars are $1\sigma$ Poisson uncertainties. The curves are the best-fit PL and LN models, both truncated at $\mathrm{S/N} = 9$ and fitted to the unbinned S/N values. $\Delta$ELPD relative to the top-ranked model is also shown in the top right, along with its standard error.
\label{fig:1937-rate}}
\end{figure*}

The \SN{} distribution for PSR~B1937+21 is shown in Figure \ref{fig:1937-rate}. It appears to follow a power law.  \citet{James2019-fa} show that when the fluence distribution is independent of pulse width, smearing due to DM offset and modulation due to scintillation, the \SN{} distribution follows a power law with the same index as the fluence distribution. Our data satisfy these conditions. As discussed above, the widths and DM offsets of detected pulses are set by the instrument, not by the pulses. The scintillation gain is also independent of a pulse's energy. Finally, the energy of a pulse is directly proportional to its fluence (see Eq.~\ref{eq:energy}). Therefore, the \SN{} distribution of pulses has the same shape and power law index as the energy distribution.

The effective detection limit is also impacted by the process used for classification of pulses. If such a process is biased towards rejecting pulses close to the detection limit, the effective limit rises. \citet{James2019-fa} discuss this bias for manual classification, but the same bias applies to any classifier that has an acceptance rate which increases with \SN{}. The GREENBURST pipeline uses \textsc{FETCH} as the classifier, whose recall also increases with \SN{} \citep[][Section 6.3]{Agarwal2020-at}. Therefore, we only analyze the shape of the distribution above a lower cut-off \SN{}, $s_{\min}$. We outline the procedure to determine $s_{\min}$ after introducing the two models under investigation.

The first model we test for the distribution of \SN{} above $s_{\min}$ is a PL with probability density
\begin{equation}
p_{\rm PL}(s\,|\,\alpha) = \frac{\alpha}{s_{\min}}\left(\frac{s}{s_{\min}}\right)^{-(\alpha+1)},
\label{eq:pl}
\end{equation}
and survival function $P(>s) = (s/s_{\min})^{-\alpha}$. We fix its lower limit at $s_{\min}$, so that the only free parameter is the index $\alpha$. The second is an LN truncated at $s_{\min}$. In this case, the probability density is 
\begin{equation}
p_{\rm LN}(s\,|\,\mu,\sigma) = \frac{1}{Q(z_{\min})}\,\frac{1}{\sqrt{2\pi}\,\sigma s}
\exp\!\left[-\frac{(\ln s-\mu)^2}{2\sigma^2}\right],
\label{eq:ln}
\end{equation}
where $z_{\min} = (\ln s_{\min}-\mu)/\sigma$ and $Q(z)$ is the probability that a standard normal variable exceeds $z$ \citep{Zaninetti2017-fq}. The factor $1/Q(z_{\min})$ normalizes the LN over the range of the fitted sample. The PL is a distinct feature of GP emission and the LN describes the energy distribution of normal SPs for most pulsars \citep[see, e.g.,][]{Mickaliger2018-ir, Keith2026-oh}.

We determine $s_{\min}$ following the procedure outlined by \citet{Macquart2018-of} and also followed by \cite{James2019-fa}. If pulses close to the detection limit are missed, the distribution above it can flatten or even have an inverse slope. As a result, an index fitted from pulses at the detection limit and higher would be biased to be low. Above $s_{\min}$ where the sample can be considered complete, the index of a PL does not depend on where the sample is cut because a PL is scale invariant. We find this $s_{\min}$ by estimating the PL index above a range of cuts, $s_{\rm cut}$, and determining the lowest $s_{\rm cut}$ above which the index stays constant. For each $s_{\rm cut}$, we use the maximum-likelihood estimator (MLE) of the index in Eq.~(\ref{eq:pl}), corrected for its bias in small samples,
\begin{equation}
\alpha' = \frac{N-1}{\sum_{i=1}^{N} \ln(s_i/s_{\rm cut})}, \qquad
\sigma_{\alpha'} = \frac{N\alpha'}{(N-1)(N-2)^{1/2}},
\label{eq:alphacut}
\end{equation}
where the sum runs over the $N$ pulses with $s_i \ge s_{\rm cut}$ \citep[][Eqs. 3, 4 and 6]{James2019-fa}. For a PL, the likelihood is dependent on the data only through the number of pulses above the cut, $N$, and the sum $\sum_i \ln(s_i/s_{\rm cut})$. Eq.~\ref{eq:alphacut} uses the same two quantities, so it contains all the information the data have about $\alpha$. It is also fast to calculate, so we use it to scan for $s_{\rm cut}$. For the final fits, we sample the posterior instead, since the comparison with the LN below requires posterior samples for both models. Estimates at neighboring cuts share most of their pulses, so they are strongly correlated and scatter much less than their uncertainties \citep[][Section 4]{James2019-fa}. We find that for $s_{\rm cut} \ge 9$, $\alpha'$ remains constant at $\sim$3.0. Below 9 it flattens steadily, to $2.73 \pm 0.18$ at $s_{\rm cut} = 8$. The number of pulses provides another test to verify this cutoff. For a PL with $\alpha' = 2.95$ starting at $s_{\rm cut} = 9$, the 182 pulses above the cut suggest there to be $76 \pm 9$ with $8 \le$ \SN{} $< 9$, but the observed sample contains only 52. We therefore adopt $s_{\min} = 9$, which leaves 182 pulses.

To evaluate which of the two models better approximates the process that generated the observed \SN{} distribution, we sample the posterior of the parameters of each model using Hamiltonian Monte Carlo with the No-U-Turn Sampler \citep{Hoffman2011-bf}, as implemented in the \textsc{NumPyro} library \citep{Phan2019-df}. For $\alpha$ and $\sigma$, we use half-normal priors with a scale of 5 and 2, respectively. The prior for $\mu$ is a normal with zero mean and a standard deviation of 3. We compare the models using the expected log-predictive density (ELPD), which we estimate with a leave-one-out cross validation (LOO-CV) analysis \citep{Vehtari2015-cs, Kumar2019-jy}. Like Eq.~(\ref{eq:alphacut}), this method makes use of each individual pulse. We point out that a least-squares fit to a binned distribution (as done for example by \citealt{Parthasarathy2021-si}) is biased for heavy-tailed data, where sparse bins violate the assumption of Gaussian errors \citep{Cash1979-je, Clauset2009-nb}.

We show the \SN{} distribution predicted by each model in Fig.~\ref{fig:1937-rate}, along with the difference in ELPD ($\Delta$ELPD) and its standard error (SE). The two models have indistinguishable predictive power, because the ELPD of the PL exceeds that of the LN by only $\Delta{\rm ELPD} = 0.3 \pm 1.0$. Whenever $|\Delta{\rm ELPD}| < 4$, the two models have similar predictive performance \citep{Sivula2020-gk}. The posterior of the PL index, $\alpha = 2.97^{+0.22}_{-0.21}$, agrees with the value from Eq.~(\ref{eq:alphacut}) at $s_{\rm cut} = 9$. The shape of the \SN{} distribution alone therefore cannot tell us whether the detected pulses are GPs or the bright tail of an LN distribution of normal SPs. Consequently, we move towards physical arguments.

We first estimate the \SN{} normal SPs would have if they were detected by our instrument. \citet{Jenet2004-et} suggest that PSR~B1937+21's normal single-pulse emission at L-band shows no pulse-to-pulse fluctuations other than those caused by the interstellar medium. Their results allow for only small intrinsic fluctuations, so each SP can be assumed to contain approximately the average fluence, $\langle F\rangle = S_{1400}P = 21.65$ \jyus. With widths of $\sim$1\,$\mu$s, GMPs are not resolved by the 256\,$\mu$s sampling time of our instrument. Therefore, they can only add fluence to that of an SP in the same sample. Since $\langle F\rangle$ already includes the GMPs, they change the fluence of individual SPs but not their average. This $\langle F\rangle$ gives $g = 1.8$ (Table~\ref{tab:table}). The fluence noise of one sample is $\sigma_1 = F_{\rm lim}/8$. An SP with all of its energy in one sample would therefore have \SN{}$_{\rm SP} = \langle F\rangle/\sigma_1 = 8/g = 4.5$. This is an upper limit for two reasons: (i) the main pulse and interpulse are $\sim 3$ samples apart, and, like every pulse in our data, each is smeared over two to four samples; (ii) \textsc{Heimdall} carries out median subtraction to baseline the data every 2\,s from each de-dispersed time series  before applying boxcar filters \citep{Barsdell2024-kk}. These 2\,s blocks contain $\sim$1300 rotations. Since the normal emission recurs in every rotation and is comparable to the noise in each sample, the baseline contains it at $\sim\langle F\rangle/N_P$ per sample, where $N_P = P/t_{\rm samp} \sim 6$ is the number of samples per rotation. A GP, in contrast, occupies only a few samples of a single rotation. It barely changes the baseline, so its own fluence is not subtracted. A boxcar of $n$ samples that contains a fraction $f_n$ of $\langle F\rangle$ therefore gives \SN{}$_{\rm SP} = (f_n - n/N_P)\,8/(g\,n^{1/2})$. This is 1.2 for a main pulse that has a generously assumed 70 percent of $\langle F\rangle$ (compared with $\sim 64$ percent at 327\,MHz; \citealt{Mahajan2024-ze}) within two samples. A four-sample boxcar gives at most 0.8, even if it held all of $\langle F\rangle$. A normal SP therefore reaches at most \SN{}$_{\rm SP}$ $\sim 1$. We denote this contribution to the \SN{} of a pulse by $c$.

Raising the \SN{}$_{\rm SP}$ above the detection limit of \SN{} $=8$ would require a gain of $\gtrsim 7$ in an observation. This is far beyond what scintillation can do for PSR~B1937+21. Its scintillation bandwidth of $\sim 1.1$\,MHz at 1.4\,GHz \citep[see][]{Jenet2004-et} averages diffractive interstellar scintillation (DISS) over a few hundred scintles in our band, which leaves $m_{\rm D} \sim 0.1$. Its refractive interstellar scintillation (RISS) has a Kolmogorov thin-screen modulation index of only $m_{\rm R} = u^{-1/3} \approx 0.3$, for a strength of scattering $u = (\nu/\Delta\nu_{\rm d})^{1/2} \approx 36$ \citep{Rickett1990-ux}. In the 99 days during which we observed PSR~B1937+21, these give a largest expected gain of $G_{\max} \approx 2$ and $G_{\max} \lesssim 3$ even for $m_{\rm R} = 0.5$ (Eq.~\ref{eq:gmax}, Section~\ref{sec:1944}). If an observation still reached a gain of 7, nearly all normal SPs would cross the limit at once. Each detected candidate from that observation would then show a pulse from nearly every rotation. Our candidates instead each contain one SP only. The GMPs that \citet{Mahajan2024-ze} found at the phases of the normal emission at 327\,MHz are also too faint. The brightest of them, at 160 \jyus, would have only 4--7 \jyus{} at L-band. The lower value assumes a spectral index of $-2.6$, and the upper value assumes that it keeps its 46 percent share of the main-pulse fluence (Section~\ref{sec:disc}). Both are far below our detection limit. The power law index for GMP energies, $\alpha \sim 3.6$--4.0, implies far fewer than one above our detection limit in 55.2\,hr of observing. However, since GMPs have not been detected at higher frequencies, it may not be valid to assume they follow the spectrum of the normal emission. For the brightest GMP to reach our detection limit in two samples, together with the normal emission in the same samples, its spectral index would have to be flatter than $\sim -0.9$.

The fitted parameters of the LN provide further clarity. They rule out the normal SPs in two ways. First, the LN is too wide. Its width, $\sigma = 1.3 \pm 0.3$, corresponds to a modulation index of $(e^{\sigma^2} - 1)^{1/2} \approx 2.1$. Across the 68 percent interval of $\sigma$, the modulation index is at least 1.3. The normal SPs of PSR~B1937+21, in contrast, vary little beyond scintillation, which predicts a modulation index of only $\sim$0.3. Second, the LN predicts too many pulses. With $\mu = -2.06^{+1.76}_{-2.29}$, its median lies at $s = e^{\mu} \approx 0.13$, far below our detection limit. Only a small fraction $Q(z_{\min})$ of its pulses therefore lie above $s_{\min}$ (Eq.~\ref{eq:ln}). Normal SPs occur in every rotation. If they followed this LN, the $N_{\rm rot} = 1.28\times10^{8}$ rotations we observed would have given $N_{\rm rot}\,Q(z_{\min})$ pulses above $s_{\min}$. The posterior of this number has a median of $6.1\times10^{4}$ and a 68 percent interval of $1.6\times10^{3}$--$1.0\times10^{6}$, compared with the 182 we detected. Only 6 percent of the posterior samples predict 182 or fewer. Those samples have the widest LNs, with modulation indices of at least 2.2 and a median of 4.6. Therefore, no posterior sample avoids both problems. The fitted LN instead describes a rare and highly variable population of bright pulses. These are properties of GPs. We conclude that the detected pulses are GPs, whose energies are known to follow a PL \citep{Knight2006-rc, McKee2018-sb}. Neither the phase nor the width of our pulses can confirm this identification. GPs trail the peaks of the normal emission by only 45--65\,$\mu$s \citep{McKee2018-sb, Mahajan2024-ze} and are $\lesssim 1\,\mu$s wide, both far below our sampling time of 256\,$\mu$s.

\citet{McKee2018-sb} detected 4265 GPs from PSR~B1937+21 at L-band in $\sim$14\,hr and fit power laws to their binned cumulative pulse-energy distributions (their Fig.~6 and Table~2). Their indices therefore describe the survival function and compare directly with our $\alpha$. Above $\sim$2 \jyus, the distribution of all GPs follows a broken PL, with $\alpha = 3.48 \pm 0.04$ between 2 and 7 \jyus{} and $\alpha = 2.10 \pm 0.09$ above 7 \jyus. Since the points of a cumulative distribution are not independent, these uncertainties are likely underestimated \citep{Clauset2009-nb}. Above 7 \jyus, their fit rests on $\sim 35$ GPs, for which a maximum-likelihood estimate of the index would have an uncertainty of $\sim 0.35$. Among their epochs, the index varies from 1.4 to 5.8, and the GP rate from 69 to 699\,hr$^{-1}$, which they attribute to variability of the pulsar. Indices of 1.4--1.8 have been measured between 430 and 1650\,MHz \citep[see the compilation by][]{Knight2006-rc}, and \citet{Mahajan2024-ze} find $\alpha \sim 1.6$--2.0 at 327\,MHz for GPs above 1\,kJy\,$\mu$s.

Where our sample lies within these distributions depends on the scale being used, since the fluences of GPs at a given rate differ between studies by factors of a few or more \citep{Bilous2022-nh}. In fluence, our completeness limit, $s_{\min} = 9$, corresponds to $F_n = (s_{\min}/8)\,F_{\rm lim}\,n^{1/2} \approx 61$--86 \jyus{} for $n = 2$--4 (Eq.~\ref{eq:fn}). This is an order of magnitude above the break found by \citet{McKee2018-sb}. Matched by rate instead, our 3.3 GPs per hour above $s_{\min}$ correspond to their GPs above $\sim$7 \jyus. The two scales thus differ by about an order of magnitude in fluence at the same rate. In either case, our sample lies at or above their break, where our index, $\alpha = 2.97^{+0.22}_{-0.21}$, is steeper than their index of 2.10 by $\sim 2\sigma$ for the uncertainty estimated above, but within the range of values they find between epochs. Radiometer noise has a negligible effect on the fitted index for detection limits of \SN{} $\ge 6$ \citep[][Section 5]{James2019-fa}, and the normal single-pulse emission in the same samples contributes little to the difference. However, since normal single-pulse emission adds to, rather than multiplies, the \SN{} of each GP, the result of \citet{James2019-fa} does not include it. It amounts to only $c \lesssim 1$, as was discussed above. This value is the mean of $c$. GMPs only scatter $c$ around it, and the mean sets the bias to first order. For a PL of index $\alpha$, the fitted index is then, to first order in $c/s_{\min}$,
\begin{equation}
\frac{1}{\alpha_{\rm obs}} \simeq \frac{1}{\alpha} - \frac{c/s_{\min}}{\alpha + 1},
\label{eq:alphaobs}
\end{equation}
so that $\alpha_{\rm obs} = 2.97$ corresponds to $\alpha \sim 2.7$--3.0 for $0 \le c \le 1$. This implies the steeper index in our sample represents a steepening of the distribution at the highest energies. At 327\,MHz, the GP energy distribution of PSR~B1937+21 becomes steeper toward the highest energies, as found in earlier studies of PSR~B1937+21 and of the Crab pulsar \citep[][and references therein]{Mahajan2024-ze}, and our sample consists of the most energetic GPs. The steep index we measure is therefore consistent with the shape of published GP energy distributions, and does not suggest a different population of pulses.

\subsection{PSR~J1944+0907}
\label{sec:1944}

Discovered during a drift-scan survey at 430~MHz with the Arecibo telescope \citep{Champion2005-oz}, this 5.19~ms isolated MSP is notable for its higher than average transverse velocity, wide pulse profile and strong scintillation. Even though it has an observed pulse rate of 0.86/hr, all of the 24 pulses were detected on just 3 out of the 50 days when it was observed. Day A, on 05/30/2023, gave 2 pulses. Day B followed 639 days later, on 02/27/2025, with 20 pulses. Day C followed a further 245 days later, on 10/30/2025, with 2 pulses. Their \SN{} ranges from 8.2 to 13.4, and their boxcar widths are either $n = 2$ (22 pulses) or $n = 4$ (2 pulses) samples. The measured fluences range from $52$ to $86$\,\jyus.

As for PSR~B1937+21, dispersion smearing and the sampling alone account for these widths. Within each 0.23\,MHz channel, dispersion at the DM of 24.3584\,pc\,cm$^{-3}$ smears a pulse by at most 54\,$\mu$s. The smearing due to the offset between this DM and the trial DM at which a pulse is found is larger. Near this DM, the trial DMs are spaced by 0.2918\,pc\,cm$^{-3}$. In total, 9 pulses were found at a DM of 0.072\,pc\,cm$^{-3}$ below the pulsar DM and 10 were found at 0.220\,pc\,cm$^{-3}$ above it. These offsets add a broadening of 0.24\,ms and 0.74\,ms across the recorded band, respectively. Above 1.1\,GHz, which contains 85 percent of our channels, the pulses are broadened by only 0.17\,ms and 0.51\,ms. Together with the sampling, the smearing therefore broadens even a pulse much narrower than a sample to over two samples but keeps most of its energy within about two samples, so that \textsc{Heimdall} detects it with $n = 2$. The two pulses recovered with $n = 4$, one on day A and one on day B, were both found at 24.5784\,pc\,cm$^{-3}$, where the sweep across the full band covers three samples. The remaining pulses were found at more distant DM trials with offsets of 0.36\,pc\,cm$^{-3}$, 0.51\,pc\,cm$^{-3}$ and 0.66\,pc\,cm$^{-3}$. Even above 1.1\,GHz, these offsets broaden the pulses by 0.84~ms, 1.18~ms and 1.51~ms respectively. The fact that these pulses were detected with $n = 2$ implies that their \SN{} comes mainly from a narrow part of the band, potentially due to some bright scintles (see below).

If pulses above the detection limit were emitted at a constant rate, and all observing days had the same exposure and sensitivity, each of the 24 pulses would be detected on any given day with probability $1/50$. The probability that they occupy three days is, 
\begin{equation}
P(\le 3~\text{days}) = \binom{50}{3}\,\frac{3^{24} - 3\cdot 2^{24} + 3}{50^{24}} \approx 10^{-25}.
\label{eq:occupancy}
\end{equation}
Fewer days are several orders of magnitude less likely, so this is also the probability of three or fewer. A constant rate equal to the observed mean would instead produce detections on $\sim 19$ days. The detection rate therefore varied strongly between days. To measure how strongly, we treat the 47 days without detections as the quiescent state. Eq.~(\ref{eq:ratelimit}) then limits the quiescent rate to fewer than 0.064 detectable pulses per day, so that the detection days represent rate amplification of $R \ge 31$ for days A and C and $R \ge 314$ for day B. Day B detections cannot be a fluctuation of the quiescent rate. Detections on days A and C, treated individually, could be fluctuations because the probability of detecting two or more pulses on just one day out of 50 is 9\%. However, two such days would occur with a probability of only $4\times10^{-3}$.
 
\begin{figure*}[t!]
\plotone{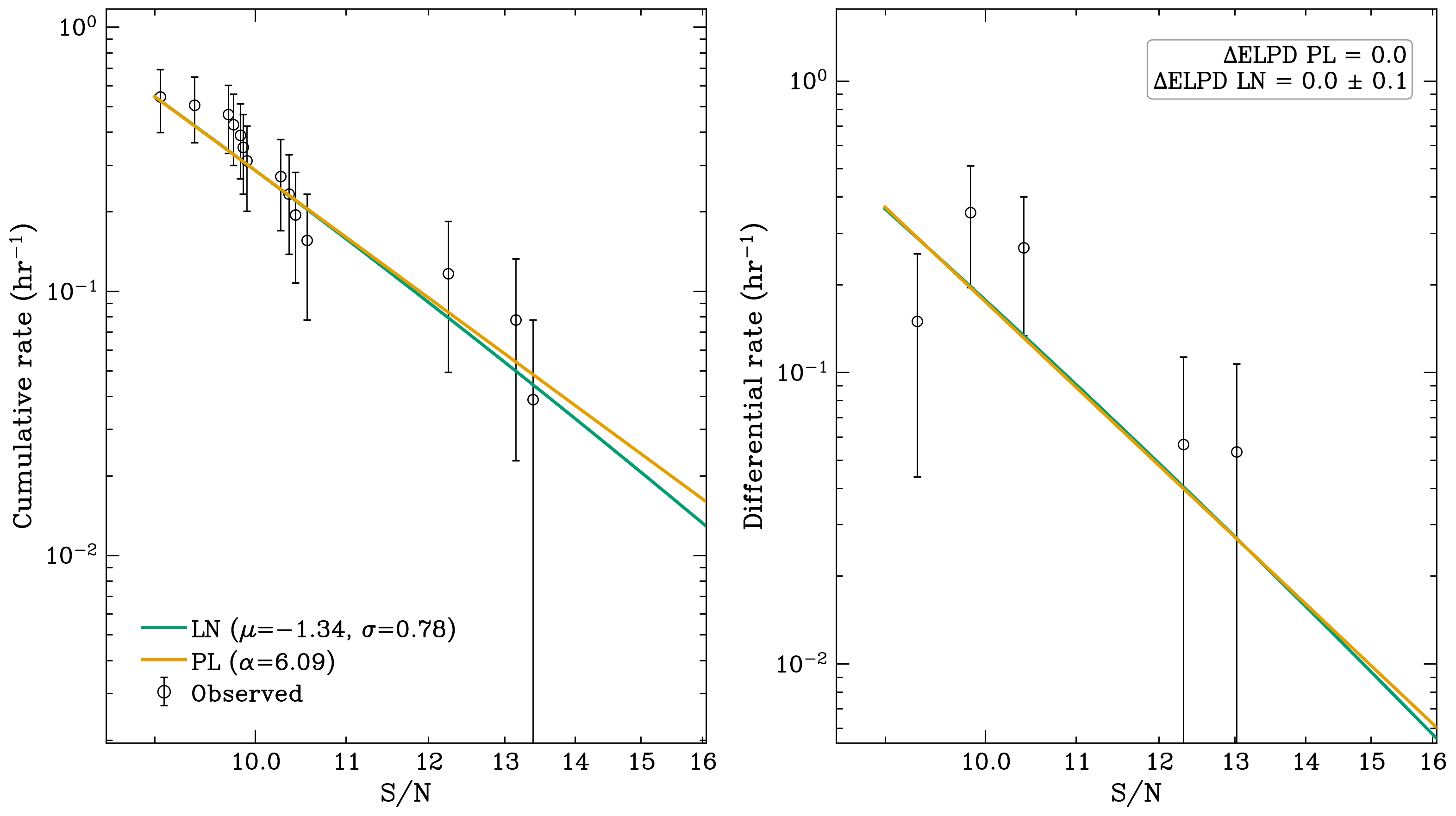}
\caption{Single-pulse S/N distribution for PSR~J1944+0907. The left panel shows the cumulative rate of pulses above a given S/N. The right panel shows the differential rate per unit S/N. Error bars are $1\sigma$ Poisson uncertainties. The curves are the best-fit PL and LN models, both truncated at $\mathrm{S/N} = 9$ and fitted to the unbinned S/N values. $\Delta$ELPD relative to the top-ranked model is also shown in the top right, along with its standard error.
\label{fig:1944-rate}}
\end{figure*}

With $g = 3.3$ (Table~\ref{tab:table}), Eq.~\ref{eq:fn} shows that each detected pulse had a fluence of at least $\sqrt{2}\,g = 4.7$\Favg{}, and the two with $n = 4$ had at least $2g = 6.6$\Favg{}. The normal emission spreads \Favg{} over a wide profile with four components \citep{Wang2024-sr}. The detected pulses thus come from the upper tail of the energy distribution, and the change in received fluence needed to produce the observed amplification depends on how steeply this tail falls. We analyze this tail as we did in Section~\ref{sec:1937}, by fitting a PL and a truncated LN to the \SN{} of the detected pulses above the completeness limit. We use $s_{\min} = 9$ again since both pulsars were searched and classified by the same pipeline. Scanning for $s_{\rm cut}$ in this case is not reliable due to the small number of pulses. Doing so shows that $\alpha'$ stays constant above $\SN{}=8$, consistent with the cut being used. As explained in Section~\ref{sec:1937}, the width, DM offset and scintillation gain of a pulse do not impact the index of a PL. We therefore combine the 14 pulses with $s \ge 9$ from all three days. Fig.~\ref{fig:1944-rate} shows their survival function together with both fits. The PL has $\alpha = 6.1^{+1.6}_{-1.4}$, and the LN has $\mu = -1.34^{+2.1}_{-2.6}$ and $\sigma = 0.78 \pm 0.27$; its median is poorly constrained, because the detected pulses sample only its upper tail. As for PSR~B1937+21, the two models predict the data equally well, with $\Delta{\rm ELPD} = 0.0 \pm 0.1$. This is expected, since the detected pulses span less than a factor of 1.5 in \SN{}, over which the survival function of the fitted LN has a logarithmic slope of $-6.1$ to $-6.7$, close to that of the PL. Whichever model describes the pulses, their distribution falls steeply above our detection limit.
 
The posterior of the PL index gives a probability of only $\sim 6\times10^{-3}$ for $\alpha \le 3.0$, the index we measure for the GPs of PSR~B1937+21. If the pulses were GPs, the normal emission in the same samples would add $c \lesssim 1.5$ to their \SN{} (Section~\ref{sec:1937}, for $f_n = 1$), and far less for this wide profile. This steepens the observed index. Eq.~\ref{eq:alphaobs} then gives a median $\alpha$ of at least 5.2. GP indices measured at lower fluences are even shallower at 1.4--2.1 (Section~\ref{sec:1937}). Steep tails are less unusual for normal SPs, whose energy distributions are generally steeper than those of GPs \citep{Bilous2022-nh}. The GMPs of PSR~B1937+21, which occur at the phases of its normal emission, also have a steeper tail than that of its GPs \citep{Mahajan2024-ze}. Comparably steep tails have been reported for some pulses classified as GPs, with $\alpha \sim 4.5$ for most GPs of PSR~B1957+20 at 327\,MHz \citep{Mahajan2018-ft} and $\alpha \approx 6$ for those of the transitional MSP J1227$-$4853 \citep{Sarkar2026-ha}. \citet{Mahajan2024-ze} suggest that those pulses from PSR~B1957+20 may be GMPs. Two further properties point to the normal emission. FAST observations show that PSR~J1944+0907 emits bright, narrow SPs, mainly in one of its four profile components \citep{Wang2024-sr}. Its magnetic field at the light cylinder, $B_{\rm LC} \lesssim 2$~T, is also an order of magnitude below 25~T, the lowest $B_{\rm LC}$ among all MSPs known to emit GPs \citep[][Table 3]{McKee2018-sb}. However, the $B_{\rm LC}$ argument is weaker because an SP with 11 times the average energy from PSR~J0030+0451, whose $B_{\rm LC}$ is similar, has been suggested to be a GP \citep{Wang2024-sr}. We therefore interpret the detected pulses as SPs from the steep tail of the normal emission. Our interpretation of their clustering below requires only that the tail be steep and holds regardless of the population the pulses belong to.
 
Due to the fact that the tail is steep, a small change in the received fluence produces a large change in the detection rate. Multiplying the fluence of every pulse in a day by a gain $G$ lowers the effective detection limit by the same factor and raises the detection rate by $G^{\alpha}$, so that a rate amplification $R$ requires,
\begin{equation}
G \ge R^{1/\alpha}.
\label{eq:gpower}
\end{equation}
For $\alpha = 6.1$, day B requires $G \ge 2.6$ (2.1--3.4 for $\alpha = 7.7$--4.7), and days A and C require $G \ge 1.8$ (1.6--2.1). These are minimum gains, because the 47 days without detections give only an upper limit on the quiescent rate, and therefore only lower limits on the rate amplifications. A GP-like PL with $\alpha = 3.0$ would instead require $G \ge 6.8$ for day B. Changes in our sensitivity cannot produce these gains, since the system temperature and usable bandwidth vary between the observing days by at most a few percent. Similar rate amplification has been seen in other sources as well. In the Crab pulsar, refractive scintillation changes the detection rate of GPs by up to two orders of magnitude between observations \citep{Doskoch2024-bz, Sokolowski2025-tl}.
 
Interstellar scintillation can produce gains of this size along this line of sight. Lorentzian fits to the autocorrelation functions of the single-pulse spectra from days A and B give a scintillation bandwidth, the half-width at half-maximum of the autocorrelation function, of $\Delta\nu_{\rm d} \sim 18$\,MHz. The pulses of day C were too weak for a measurement. NANOGrav observations gave a smaller value, $8 \pm 6$\,MHz at 1.5\,GHz \citep{Turner2021-vk}. Our value averages over the band across which $\Delta\nu_{\rm d}$ changes by a factor of $\sim$20 so it does not represent the exact value at 1.4\,GHz. The difference in $\Delta\nu_{\rm d}$ could also be due to a selection effect. If scintles are wider, fewer of them would fit in the band and as a result the integrated flux density modulates more strongly (see below). This is why days when scintles are wide are more favorable for detecting pulses. The strength of scattering, $u \sim 8.8$, places the line of sight in the strong-scattering regime, in which the flux density is modulated by both DISS and RISS. The corresponding pulse-broadening time, $\tau_{\rm d} \approx 1/(2\pi\Delta\nu_{\rm d}) \approx 9$\,ns, is negligible compared with our sampling time, so scintillation affects detectability only by modulating the flux density. Extrapolating the 430\,MHz measurements of \citet{Champion2005-oz} with the Kolmogorov scalings, $\Delta\nu_{\rm d}\propto\nu^{4.0\text{--}4.4}$ and $\Delta t_{\rm d}\propto\nu^{1.2}$, predicts $\Delta\nu_{\rm d} \sim 10$--16\,MHz and a scintillation timescale $\Delta t_{\rm d} \sim 7$\,min at 1.4\,GHz. The proper motion in the ATNF catalog \citep{Manchester2005-vc}, 26.6\,mas\,yr$^{-1}$, corresponds to a transverse velocity of 154\,km\,s$^{-1}$ at the catalog distance of 1.22\,kpc. This results in $\Delta t_{\rm d} \sim 9$\,min \citep[][Equation 2]{Champion2005-oz}. We adopt $\Delta t_{\rm d} \sim 7$--9\,min, and hence a refractive timescale $t_{\rm r} \approx (\nu/\Delta\nu_{\rm d})\,\Delta t_{\rm d} \approx 9$--12\,hr. This means an observation ($\sim 2000$\,s) on each day contains 4--5 diffractive timescales and only a fraction of a refractive timescale. Furthermore, observations that are months apart sample independent states of both regimes.

Our detection limit applies to the \SN{} integrated over the band. Since $\Delta\nu_{\rm d}$ varies across our band, we count the scintles in the usable bandwidth $\Delta\nu_{\rm u}$ as $n_f = \Delta\nu_{\rm u}^2/\int\Delta\nu_{\rm d}\,d\nu$, which reduces to $\Delta\nu_{\rm u}/\Delta\nu_{\rm d}$ for a constant width. Our $\Delta\nu_{\rm d}$ is already a band average, so $n_f \approx \Delta\nu_{\rm u}/\Delta\nu_{\rm d} \approx 38$--44. Averaging over these scintles reduces the modulation index of DISS for an SP to $m_{\rm D} \approx (1 + \eta\,n_f)^{-1/2}$. For a filling factor of $\eta \sim 0.2$--0.3, this gives $m_{\rm D} \sim 0.27$--0.34. RISS, in contrast, is broadband, so averaging over the band does not reduce its modulation index. Its thin-screen value is $m_{\rm R} = u^{-1/3} \approx 0.48$. Observed values scatter both below and above this prediction \citep{Kumamoto2021-iy}, so we adopt $m_{\rm R} = 0.3$--0.5. Approximating the gain on a day as LN with unit mean and modulation index $m$, so that $\sigma_G^2 = \ln(1+m^2)$, the gain that one day in $N_{\rm s}$ exceeds on average is,
\begin{equation}
G_{\max} = \exp\!\left[-\frac{\sigma_G^2}{2} + Q^{-1}\!\left(\frac{1}{N_{\rm s}}\right)\sigma_G\right].
\label{eq:gmax}
\end{equation}
For $N_{\rm s} = 50$, this is 1.66--1.87 for DISS alone, 1.75--2.36 for RISS alone, and 2.1--2.8 for both, whose modulation indices combine as $1 + m^2 = (1+m_{\rm R}^2)(1+m_{\rm D}^2)$. The gains required for days A and C are comparable to what DISS alone provides, whereas that for day B exceeds what either process provides alone and lies near the upper end of what the two provide together. Even with the largest gain expected in our 50 days, the intrinsic fluences of the detected pulses must have been at least 1.7--2.4\Favg{}.
 
The temporal distribution of the detections on day B distinguishes the two processes. The observation was recorded in four consecutive files of 503\,s each, and its 20 pulses fall in all four, with 6, 6, 3 and 5 pulses. A constant detection rate would produce a spread at least this uneven with a probability of 84\% (exact multinomial test with the Pearson statistic). The detections span 27.8\,min, or 3.1--4.0 diffractive timescales. They fall in two groups of 12 and 8 pulses, lasting $\sim$12 and $\sim$10\,min and separated by a 6.2 min gap. A constant rate produces a gap this long with a probability of 30\%, so the grouping is not significant. It is, however, what DISS would produce on top of a steady gain. For $\alpha \sim 6$, a modulation of $\sim$30 percent changes the detection rate by a factor of $\sim$5. The mean arrival times of the two groups are 16.7\,min apart, which is about twice the diffractive timescale. Therefore, the groups sample independent diffractive states, and each required $G \gtrsim 2.6$. DISS alone would therefore have to exceed its largest expected gain twice in one observation. A gain that persisted through the observation, as expected from RISS, accounts for both groups. For $\alpha = 6.1$, RISS alone supplies the gain required for day B once in 50 days if $m_{\rm R} \ge 0.56$, slightly above the thin-screen value, and for $\alpha = 7.7$ if $m_{\rm R} \ge 0.42$.
 
In summary, because only the steep upper tail of the pulse-energy distribution of PSR~J1944+0907 lies above our detection limit, a brightening by a factor of 1.8--2.6 raises its detection rate by factors of 30--310. Scintillation along this line of sight provides such gains: DISS can account for days A and C, and RISS, with a modulation index near its thin-screen value, for the longer and stronger amplification on day B. The detected pulses are probably normal SPs from the tail of the energy distribution rather than GPs. Like PSR B0656+14, which would have been found only as a rotating radio transient if it were about twelve times farther away \citep{Weltevrede2006-oy}, PSR~J1944+0907 would appear intermittent when observed only through its SPs with an instrument as sensitive as ours, even though its emission is consistent with being steady, as the luminosities of MSPs generally are \citep{Gitika2023-qy}.

\subsection{PSR~J1918--0642}\label{sec:1918}

Six pulses were detected from PSR~J1918--0642 ($P = 7.65$\,ms) on 4 of the 73 days it was observed: one on 03/02/2020, three within 16.7\,min on 11/01/2024, one on 02/01/2025 and one on 04/30/2026. Their \SN{} ranges from 8.0 to 11.4, and \textsc{Heimdall} recovered three of them with $n = 2$ and three with $n = 4$. With $g = 8.2$ (Table~\ref{tab:table}), Eq.~\ref{eq:fn} sets a lower limit on the observed fluence of every pulse. The pulses recovered with $n = 2$ had a fluence of at least 11.6\Favg{}, and the three with $n = 4$ at least 16\Favg{}.

The detection rate again varied between days. Six pulses would occur in four or fewer of the 73 days observed with a probability of $10^{-2}$ (Eq.~\ref{eq:occupancy}). The 69 days without detections limit the quiescent rate to fewer than 0.043 pulses per day (Eq.~\ref{eq:ratelimit}). At this rate, 3 of the 73 days would be expected to contain a pulse detection which is why days with an SP are not surprising. However, the day 11/01/2024 represents a rate amplification of $R \ge 69$. Three or more pulses in any one of 73 days would occur with a probability of only $1\times10^{-3}$. For a fluence distribution tail as steep as that of PSR~J1944+0907 ($\alpha = 6.1$), Eq.~(\ref{eq:gpower}) requires $G \ge 2.0$ for this day (1.7--2.5 for $\alpha = 7.7$--4.7). A GP-like tail with $\alpha = 3.0$ would require $G \ge 4.1$.

Scintillation provides gains of about this magnitude. NANOGrav measured $\Delta\nu_{\rm d} = 9\pm3$\,MHz \citep{Turner2021-vk} and $14.9\pm5.1$\,MHz \citep{Levin2016-tg} at 1.5\,GHz. The two scintles near 1.2\,GHz in the spectrum of the 02/01/2025 pulse, each with a full width of $\sim$10\,MHz, are consistent with these values. RFI masking prevents a similar measurement for the pulses of 11/01/2024 and the pulse of 04/30/2026 is not bright enough for such a measurement. With $n_f$ as defined in Section~\ref{sec:1944} and $\Delta\nu_{\rm d}\propto\nu^{4.4}$, these values give $n_f \sim 50$--80, and hence $m_{\rm D} \sim 0.20$--0.31. The strength of scattering, $u \sim 11$--15, gives a thin-screen RISS modulation index of 0.41--0.45, and we again adopt $m_{\rm R} = 0.3$--0.5. For $N_{\rm s} = 73$, Eq.~(\ref{eq:gmax}) then gives $G_{\max} = 1.5$--1.9 for DISS alone, 1.8--2.5 for RISS alone, and 2.1--2.9 for both. These gains suffice for a steep tail but not for a GP-like one. The refractive modulation of this pulsar is known to be strong. At 1380\,MHz, \citet{Janssen2010-ja} saw its scintles widen from $\sim$5\,MHz to a single scintle across their 160-MHz band within a month, and they failed to detect it in $\sim$20 percent of their observations. Unlike for PSR~J1944+0907, however, the diffractive timescale, $\Delta t_{\rm d} > 30$\,min \citep{Turner2021-vk}, exceeds an observation, so the timing of the three pulses cannot separate DISS from RISS.

Even with the largest gain expected in our 73 days, the intrinsic fluence of the pulses was at least 4--6\Favg{}. As for PSR~J1944+0907, the evidence points to the tail of the normal emission rather than to GPs. FAST shows bright, narrow SPs confined to the central component of the main pulse \citep{Wang2024-sr}, and PSR~J1918--0642's $B_{\rm LC} = 0.9$\,T is among the lowest in our sample (Fig.~\ref{fig:blc-g}). With only six pulses, we cannot measure the tail index but the clustering itself favors a steep tail. A GP-like tail would require $G \ge 4.1$ which is more than the largest gain expected in our 73 days observed.

\subsection{PSR~J2214+3000}\label{sec:j2214}

PSR~J2214+3000 ($P = 3.12$\,ms), a black widow in a 10.0 hr orbit, emitted a single detectable pulse in the 54 days it was observed for a total of 23.5~hr. It was detected on 04/26/2024 at 15:23:18 UTC (topocentric), with \SN{} of 9.6, and was recovered with $n = 2$ (Fig.~\ref{fig:pulses}). With $g = 20$ (Table~\ref{tab:table}), it had a fluence of at least 28.3\Favg{}, a lower limit well above those for PSRs~J1944+0907 and J1918--0642.

After further RFI mitigation of this candidate's data, we noted a weaker pulse close to the main one (Fig.~\ref{fig:pulses}). It arrived one spin period after the first, within our 256-$\mu$s sampling. \textsc{Heimdall} did not report it, since it lies below our threshold. Against the noise of the same data, a boxcar with $n = 2$ at its predicted arrival time gives \SN{} of only 3.0 over the full band. The first pulse is strongest at 1.16--1.76\,GHz, where it has an \SN{} of 11.1. Across the same range, the second pulse has an \SN{} of 4.5. No other time sample in that range exceeds \SN{} of 3.3. The second pulse's fluence there is $\sim$0.4 times that of the first pulse, so it still had a fluence of at least 11\Favg{}. The pair also supports their origin being PSR~J2214+3000. We count only the first pulse in Table~\ref{tab:table}, as the second pulse is below the threshold of our search.

Scintillation cannot account for these energies. The scintillation bandwidth at 1.5\,GHz lies between $23\pm18$\,MHz \citep{Levin2016-tg} and the $\sim$50\,MHz adopted by \citet{Lam2019-at}. The estimates of Section~\ref{sec:1918} then give $n_f \sim 14$--31, $m_{\rm D} \sim 0.31$--0.51, and a thin-screen $m_{\rm R} \sim 0.48$--0.55. We use the upper limits to estimate the maximum gain possible due to scintillation. For both processes together, Equation~(\ref{eq:gmax}) gives $G_{\max} = 3.4$ in 54 days. Therefore its intrinsic fluence was at least $\sim$8\Favg{}. The second pulse is impacted by the same gain, since one rotation is significantly shorter than any scintillation timescale. Hence the factor of $\sim$2.6 between their energies is intrinsic.

The binary orbit offers the only other source of amplification. Plasma lenses in the outflows of spider binaries can magnify pulses near eclipse. In PSR~B1957+20 at 311--359\,MHz, magnifications reach 70--80 at specific frequencies. They occur at the eclipse edges and within $\sim$0.1 in orbital phase of superior conjunction at $\phi = 0.25$ \citep{Main2018-tc, Lin2022-wf}. In PSR~B1744$-$24A, pulses up to 40 times the mean at 0.8--2\,GHz cluster near eclipse ingress and egress \citep{Bilous2019-xq}. In the black widow PSR~J1720$-$0533, lensing during eclipse ingress at L-band produced magnifications of only 0.4--1.6 \citep{Wang2021-ui}. In all three systems, the lensing plasma also eclipses the pulsar.

PSR~J2214+3000 shows no clear sign of such plasma. EPTA timing over 8.4\,yr at 0.35--1.5\,GHz and 12\,yr of Nan\c{c}ay timing at 1.4\,GHz found no eclipses \citep{Bak-Nielsen2020-bp, Blanchard2025-fx}. The only reported eclipse rests on a single $\sim$38-min uGMRT observation on 2022 November 11 \citep{Kumari2025-uh}. The pulsar was reported undetected at 300--500\,MHz from $\phi = 0.23$ to the end of the observation at 0.26. At 550--750\,MHz, it was reported to be fading in that phase range. However, in their phase-time plot (their Fig.~1a), the 300--500\,MHz pulse fades only briefly and reappears before the end of the reported eclipse. The 550--750\,MHz pulse fades more and does not recover. A plasma eclipse would affect the lower frequencies more strongly. PSR~J2234+0944, observed the same day, behaves similarly but was interpreted differently. Its pulse seen in the 550--750\,MHz band is also seen to fade late in the observation (their Fig.~1b), yet the authors noted no eclipse in that band. Furthermore, for its non-detection at 300--500\,MHz, ionospheric scintillation was considered as an alternative to eclipsing. For PSR~J2214+3000, similar signatures were presented as an eclipse without that alternative. Moreover, no egress or excess DM was reported and two later observations covering $\phi = 0.18$--0.33 showed no eclipse. We therefore do not treat this event as an eclipse. We regard PSR~J2214+3000 as non-eclipsing, as its low mass function also suggests \citep{Bak-Nielsen2020-bp, Kumari2025-uh}.

The pulse properties also argue against lensing. We barycentered its arrival time and folded it using the EPTA ephemeris of \citet{Bak-Nielsen2020-bp}. Measuring $\phi$ from the ascending node, the pulse arrived at $\phi = 0.038$, with a formal uncertainty of $10^{-5}$. That is 2.1\,hr before superior conjunction, far outside the phases where lensing has been seen in PSR~B1957+20. The pulse would also need a magnification of $\gtrsim 8$ beyond scintillation, at a frequency where refraction is weaker than at 330\,MHz by a factor of $\sim$20. Finally, strongly lensed pulses are highly chromatic \citep{Main2018-tc,Lin2022-wf,Bilous2019-xq}, whereas the spectrum of the first pulse shows no narrow-band amplification.

The emission of this pulse must be intrinsic, and PSR~J2214+3000 is a natural GP candidate. Its radio and $\gamma$-ray peaks are nearly phase-aligned \citep{Guillemot2012-gi}, as in the GP emitting PSRs~B1937+21 and B1957+20. \citet{Kramer2026-vm} place it among MSPs whose radio emission comes only from near the light cylinder. Its two components lie $\sim$180$^\circ$ apart, both align with $\gamma$-ray peaks, and their position angles are flat. PSR~J2214+3000's SPs also show high variability. Their rms jitter is 3.3 percent of the period, against a median of 1.4\% for the NANOGrav sample \citep{Lam2019-at}. Its $B_{\rm LC} = 6.0$\,T is still below the values of known GP emitters (Section~\ref{sec:1944}), but it is 3--7 times higher than those of PSRs~J1944+0907 and J1918--0642, and $B_{\rm LC}$ is in any case a poor indicator of GP rates \citep{Knight2006-rc}.

Neither scintillation nor plasma lensing can explain this pulse's fluence of at least $\sim$8\,\Favg{}. The emission properties of PSR~J2214+3000 also resemble those of known GP emitters. We therefore regard it as a GP candidate. However, the second pulse that we see weakens the GP hypothesis. If such a pulse was not unusual, we would expect more such pulses to have been detected in the same observation. This implies that the two pulses might not be completely independent. Both of them being GPs is even more unlikely. GP arrival times in PSR~B1937+21 follow Poisson statistics, and none of the GPs found by \citet{McKee2018-sb} fell in consecutive rotations. GP emission can be correlated, but the causally related bursts found in PSR~B1937+21 lie within a single GP and less than a microsecond apart \citep{Mahajan2024-ze}. A GP origin would thus require the GPs of PSR~J2214+3000 to be correlated across rotations. Moreover, a single pulse does not allow us to infer the energy distribution, which is the most effective discriminator between GPs and SPs. We are also unable to resolve the structure within the pulse which is sometimes seen in GPs. Coherently de-dispersed observations could confirm whether this MSP emits GPs, since GPs should be narrow and aligned with the $\gamma$-ray peaks.

\begin{figure*}[t!]
\plotone{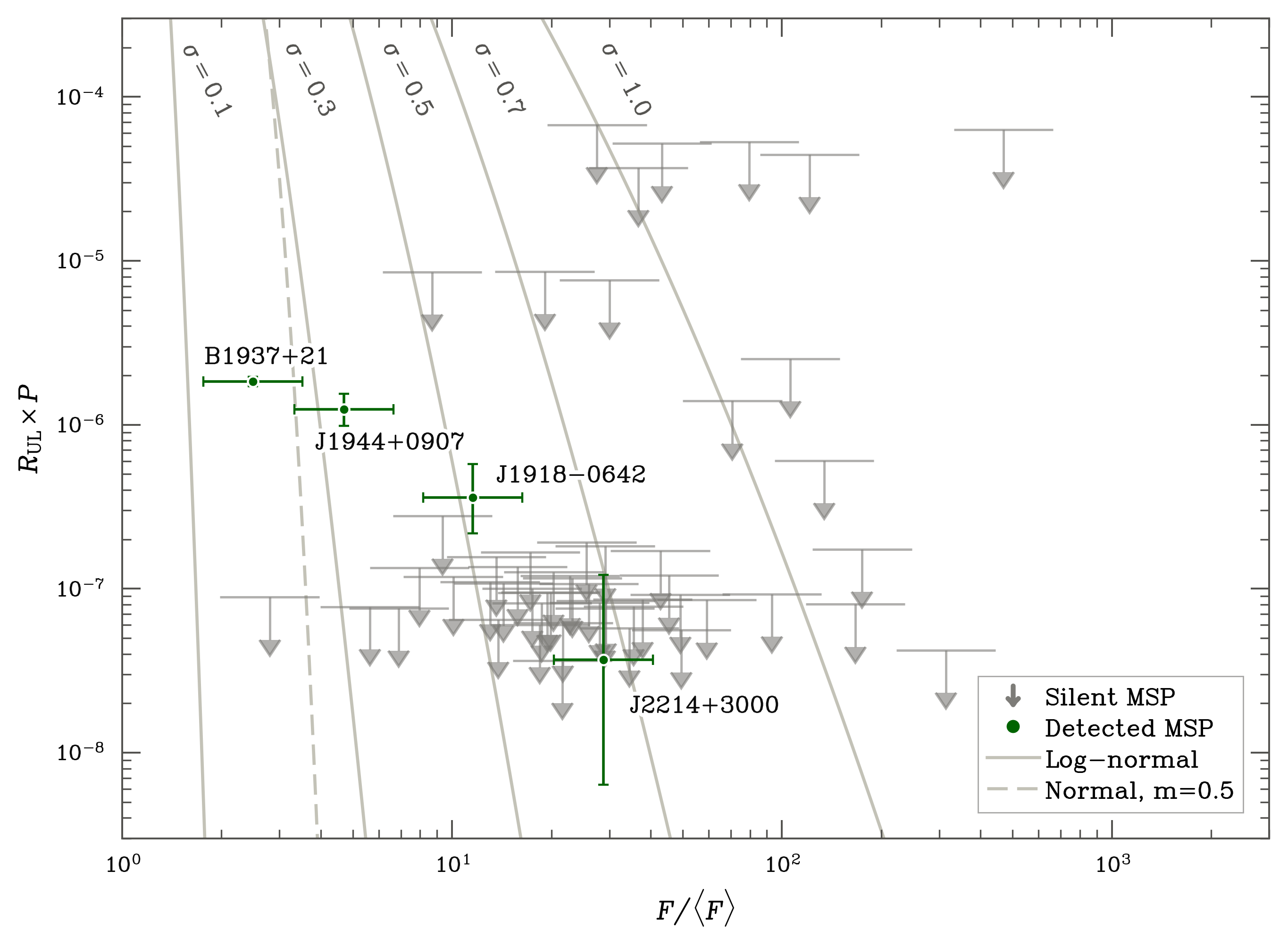}
\caption{Upper limits on the per-rotation probability of emitting a detectable single pulse, $R_{\rm UL}\,P$, as a function of the fluence-limit ratio $g = F_{\rm lim}/\langle F\rangle$, for the 52 undetected MSPs with cataloged L-band flux densities. Each bar spans $g$ to $2g$, reflecting the range of fluences required for detection depending on pulse width (Eq.~\ref{eq:fn}), with the arrow at the geometric mean $\sqrt{2}\,g$. Curves show the per-rotation probability of exceeding the detection threshold for log-normal (solid) and normal (dashed) pulse-energy distributions of varying width. A distribution is excluded at 95\% confidence if its curve passes above an MSP's bar.
\label{fig:undetc}}
\end{figure*}

\needspace{2\baselineskip}
\subsection{Undetected MSPs}\label{sec:undetc}

There are 83 Galactic MSPs from which we did not detect an SP. We use their radio silence to set limits on their single-pulse emission rate and the width of their pulse-energy distribution. Of the 83, only 52 have a reported flux density at L-band. We use two quantities to explore the contrasts in this sample: the fluence-limit ratio $g$ and the upper limit $p_{0}$ on the per-rotation probability of emitting a detectable pulse, as defined in Eq.~\ref{eq:p_0}. Fig.~\ref{fig:undetc} shows how each MSP falls on the plane defined by the two aforementioned quantities. As identified in Eq.~\ref{eq:fn}, a pulse spread over $n$ samples needs $\sqrt{n}$ times the one-sample fluence when it is inside the matched boxcar. We allow $n = 1$--4 so each MSP's bar spans $g$ to $2g$ in Fig.~\ref{fig:undetc}. Its arrow sits at the geometric mean of the two, $\sqrt{2}\,g$. 

Assuming an LN or a normal single-pulse energy distribution, $g$ and $p_0$ constraint the variability of the MSP's single-pulse emission. Six of the seven MSPs studied by \citet{Shannon2014-zv} had generalized LN pulse-energy distributions, and only one preferred a normal. We set the mean of each distribution to $\langle F\rangle$, so that each has only its width as a free parameter. For an LN, $\sigma$ is the standard deviation of $\ln F$. For a normal, $m$ is the standard deviation of $F/\langle F\rangle$, the modulation index. The fraction of pulsar rotations that emit a pulse above $x$ is then,
\begin{equation}
S_{\rm LN}(x;\sigma) = \frac{1}{2}\,{\rm erfc}\left[\frac{\ln x + \sigma^2/2}{\sqrt{2}\,\sigma}\right],
\end{equation}
\begin{equation}
S_{\rm N}(x;m) = \frac{1}{2}\,{\rm erfc}\left[\frac{x-1}{\sqrt{2}\,m}\right],
\end{equation}
for the LN and normal distribution respectively. An LN has modulation index $(e^{\sigma^2}-1)^{1/2}$. The curves for $\sigma = 0.1$, 0.3, 0.5, 0.7 and 1.0 are shown in the figure and correspond to modulation indices of 0.10, 0.31, 0.53, 0.80 and 1.31. If a curve passes above an MSP's rate limit, that distribution predicts more pulses than were observed and it is then excluded at 95\% confidence. We evaluate the constraints at $2g$, the right end of each bar. This is the highest threshold we allow and so it gives the most conservative constraint. At these thresholds ($2g \geq 2$), a wider distribution of either type predicts more pulses above the threshold. Each threshold therefore sets an upper limit on the width, $\sigma_{\max}$ or $m_{\max}$. A width counts as excluded only if the whole bar lies below its curve. In the case when an arrow is below a curve but the end of its bar is not, the MSP is counted with the next wider curve. At $m = 0.5$, 2.3\% of pulses sampled from the normal distribution have negative fluence and this percentage increases with increasing $m$. For the LN, we stop at $\sigma = 1$ since that is about twice as wide as the widest published width of an MSP's pulse-energy distribution \citep{Shannon2014-zv,Feng2021-ky}. Table~\ref{tab:ln_constraints} gives the number of MSPs for which $\sigma_{\rm max}$ is constrained to be within a pair of curves. In total, 39 MSPs require $\sigma < 1$. The only MSP that requires $\sigma < 0.3$ is PSR~J1643$-$1224, which also has the lowest $g$ of 2.0 after PSR~B1937+21. To the best of our knowledge, no pulse-energy distribution has been published for it. No MSP constrains the normal model for $m \leq 0.5$ because its tail is too narrow to reach our thresholds. Even at $m = 0.5$, excluding it would require $g \lesssim 1.8$, and no MSP in our sample has $g$ that low.

\begin{deluxetable}{lc}
\tablecaption{Constraints on the widths of a log-normal pulse-energy distribution
\label{tab:ln_constraints}}
\tablehead{
    \colhead{Range of $\sigma_{\max}$} &
    \colhead{Number of MSPs}
}
\startdata
$0.1 \leq \sigma_{\max} < 0.3$ & 1 \\
$0.3 \leq \sigma_{\max} < 0.5$ & 3 \\
$0.5 \leq \sigma_{\max} < 0.7$ & 17 \\
$0.7 \leq \sigma_{\max} < 1.0$ & 18 \\
No constraint for $\sigma \leq 1.0$ & 13 \\
\hline
Total & 52
\enddata
\tablecomments{
Each row shows the number of MSPs whose strongest
constraint falls within the indicated range.
A width is constrained only when all of the error
bar lies below a model curve.
}
\end{deluxetable}

Our results require $\sigma < 0.7$ for 21 MSPs and $\sigma < 0.5$ for 4. Published single-pulse energy distributions of MSPs have $\sigma \sim 0.3$--0.5 \citep{Shannon2014-zv,Feng2021-ky}. Only our 4 constraints below $\sigma = 0.5$ are therefore within the range of variability measured in previous MSP single-pulse studies. An LN with $\sigma = 1$ puts 5.5\% of pulses above three times the mean and 1.7\% above five times the mean. Our constraints exclude such an LN for 39 of the 52 MSPs. For the other 13, our thresholds are too high or our exposures too short to test it. Under a normal distribution with $m \leq 0.50$, silence is expected for all 52 MSPs. Therefore, our constraints specifically constrain the heaviness of the tail of the distributions and not the central width.

Fig.~\ref{fig:undetc} is useful in another way as well. It places MSPs with varying fluxes, periods and exposures on common axes. Any pulse-energy distribution can be plotted on it. It can also be used to guide future MSP single-pulse searches. A telescope that is $k$ times more sensitive would decrease every threshold by $k$, moving each MSP to the left by that factor. A longer exposure would lower the rate limit instead, moving the MSP down. Near our limits, the reference curves fall as $x^{-5}$ for $\sigma = 1$, as $x^{-15}$ to $x^{-19}$ for $\sigma = 0.3$ and as $x^{-45}$ or faster for $\sigma = 0.1$. A factor of $k$ in sensitivity is therefore worth at least $\sim k^{4}$ in exposure, for $k$ up to a few. The MSPs with the smallest $g$ are therefore the best targets.

\begin{figure}[ht!]
\plotone{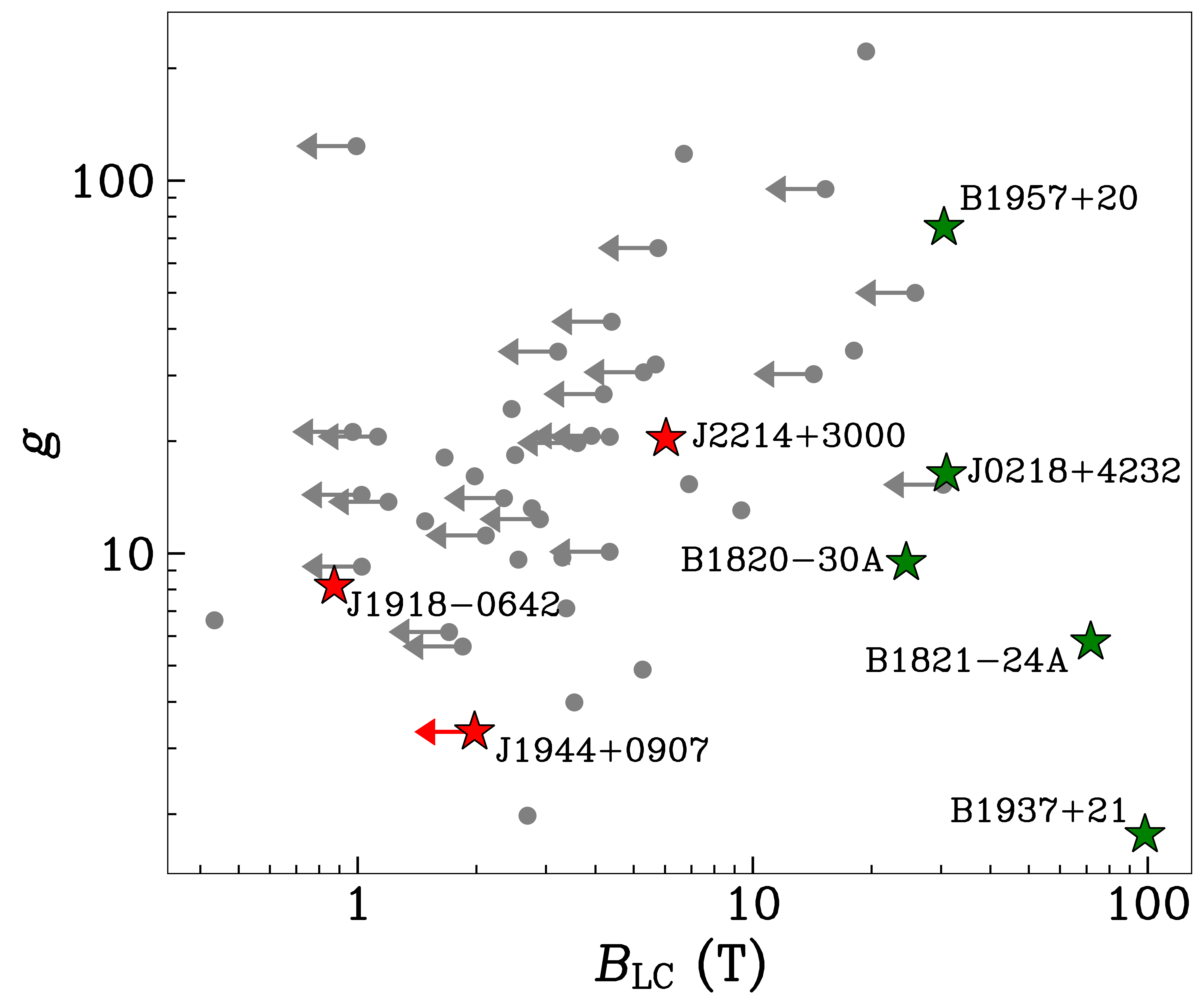}
\caption{Ratio $g = F_{\rm lim}/\langle F\rangle$ against the magnetic field at the light cylinder, $B_{\rm LC}$. Red stars mark MSPs from which we detected pulses, green stars mark known GP emitters, including PSR~B1937+21, and gray circles mark the undetected MSPs. Arrows mark upper limits on $B_{\rm LC}$. Globular-cluster GP emitters are also included here for reference.
\label{fig:blc-g}}
\end{figure}

The reference curves apply the same tail models to every MSP. The heaviest known tails, however, belong to GP emitters, and all known MSP GP emitters have $B_{\rm LC} \geq 25$\,T. Fig.~\ref{fig:blc-g} places each MSP we observed in the plane of $B_{\rm LC}$ and $g$, together with these emitters. Detection of SPs is not correlated with $B_{\rm LC}$. Our detections have $B_{\rm LC}$ ranging from $\sim1$--100\,T, the same as the general sample. The eight undetected MSPs whose $B_{\rm LC}$ may exceed 10\,T all have $g \gtrsim 15$. Their silence therefore limits only pulses with at least $\sim$24--340 times the average energy of a rotation. Conversely, the four undetected MSPs with $g < 6$, which we probe deepest, have $B_{\rm LC} \lesssim 5$\,T. Most known GP emitters lie in the quadrant with high $B_{\rm LC}$ and low $g$. The same quadrant contains only a few undetected MSPs.

\subsection{DNS Binary Pulsars}\label{sec:dns}

At the end of Table~\ref{tab:table}, we also present the three DNS binary pulsars that pass the same selection as the MSPs. Together they were observed for 237\,hr.

PSR~J0737--3039A is the 22.7-ms pulsar in the only known double pulsar system \citep{2003Natur.426..531B,2004Sci...303.1153L}. We detected 20 SPs in 92\,hr over 20 days, with a detection fraction of 0.50, second only to PSR~B1937+21 (Table~\ref{tab:detects}). Its pulse rate of 0.22\,hr$^{-1}$ means a pulse was detected once every $\sim7\times10^5$ rotations. The fluence distribution of the detected pulses is shown in Fig.~\ref{fig:hist-flux}. The highest detected fluence was 98~\jyus and the lowest was 51~\jyus. PSR~J0737--3039A has the lowest fluence-limit ratio, $g=0.49$, of the observed pulsars with a cataloged flux at 1400\,MHz. All pulses had a width of 2 or 4 samples, resulting in a detection limit of 0.69--0.98~$\langle F\rangle$. The detected pulses had fluences of 0.7--1.4$\langle F\rangle$. This means that the detected pulses are not unusually energetic. It is their widths that make them unique. Each pulse is $\lesssim$1~ms wide whereas both of the pulse-profile components are $\sim4$~ms wide at their base \citep{Ramachandran2004-oi}. It may be that in most rotations, the emission spreads over a longer time and remains below our detection threshold. 

Two earlier studies discussed single-pulse emission from PSR~J0737--3039A using one set of GBT observations at 820\,MHz. \citet{McLaughlin2004-vg} reported that SPs from PSR~J0737--3039A were visible in the background of a plot of SPs from its companion, PSR~J0737--3039B. They described these SPs as very stable in flux. \citet{Ramachandran2004-oi} studied the variability of the SPs using a phase-resolved modulation index, $m$. This index is defined as the ratio of the standard deviation of the flux at a given pulse phase, with noise removed, to the mean flux there. They reported $m\sim1$ at the peaks of the two profile components and significantly higher at the inner edge of each component. They reasoned that interstellar scintillation would contribute only $m\sim0.07$ and hence the observed variability is intrinsic to the single-pulse emission. Our observations show that this variability includes rare rotations where a single narrow pulse has a fluence of $\sim\langle F\rangle$. We recommend dedicated follow-up observations of PSR~J0737--3039A with higher sensitivity and time resolution, to characterize its single-pulse energy distribution.

PSRs~J1757--1854 \citep{Cameron2018-tv} and J1946+2052 \citep{Stovall2018-rc} are the other two DNS binary pulsars observed. We did not detect SPs from either. PSR~J1757--1854 was observed for 141\,hr over 38 days, resulting in a 95\% pulse rate limit of 0.021\,hr$^{-1}$. With $g=15$, this excludes LN pulse-energy distributions wider than $\sigma=0.7$, evaluated at $2g$ as in Section~\ref{sec:undetc}. PSR~J1946+2052 was observed for only 4.2\,hr over 3 days. Its rate limit of 0.71\,hr$^{-1}$ at $g=35$ does not constrain its pulse-energy distribution.

\section{Connection to FRBs}
\label{sec:frb}

Having examined the single-pulse properties of individual MSPs and placed limits on the broader population, we now discuss, in the spirit of the original design of the GREENBURST experiment, the implications of our results for the connection (if any) between MSPs and FRBs.

Although magnetars are currently the leading candidates for FRBs \citep{Zhang2023-sb}, GPs from pulsars remain a viable alternative origin \citep{Cordes2016-mk, Connor2016-uf}. These proposals invoke young pulsars like the Crab. The repeating FRB~20200120E extends the scenario to MSPs. This FRB is localized to a $\sim$10~Gyr-old globular cluster in M81, and such clusters are unlikely to host young pulsars or magnetars but may contain many MSPs \citep{Bhardwaj2021-xx, Kirsten2022-ud}. \citet{Kremer2021-qp} show that the spin-down luminosity of a typical MSP exceeds the time-averaged luminosity of FRB~20200120E, although reaching the peak luminosity of its bursts might require relativistic beaming of the MSP emission. They also argue that globular clusters contain enough MSPs to exceed the number of inferred sources similar to FRB~20200120E, unless each MSP spends at most $\sim10^{-4}$ of its time in an observable active state during which it emits FRB-like pulses. \Citet{Van_Ruiten2026-gv} found no strong link between the GPs of PSR~M28A (B1821--24A) and the bursts of FRB~20200120E. However, they suggested that hundreds of hours of monitoring could reveal rare, highly luminous pulses. Such pulses are plausible if the GP energy distribution flattens at high energies, a behavior reported for PSR~B1937+21 by \citet{McKee2018-sb}. PSR~B1937+21 has the strongest magnetic field at the light cylinder among known GP emitters \citep{Knight2006-rc, McKee2018-sb}. The 55.2\,hr of data we have collected, four times the exposure analyzed by \citet{McKee2018-sb}, therefore offer a direct test of this scenario.

In contrast to the flattening reported by \citet{McKee2018-sb} above 7~\jyus (with a power law index of $2.10 \pm 0.09$), our observations show that the GP energy distribution of PSR~B1937+21 follows a single, steeper power law ($\alpha = 2.97^{+0.22}_{-0.21}$; Section~\ref{sec:1937}). Our sample starts at $s = 9$, where a GP would have a fluence of $\sim$61\,Jy\,$\mu$s. Hence, all of the pulses detected by GREENBURST lie well above the point where \citet{McKee2018-sb} suggest evidence for flattening of the power law. According to the power law of \citet{McKee2018-sb}, 34 pulses would be expected with $s > 20$ but we detect only 17, which is also exactly what our single power law predicts. The lack of flattening that our data show also matches what is seen for the GP energy distribution of PSR~M28A \citep{Van_Ruiten2026-gv}. However, energy distributions of the currently known repeating FRBs are different. Outside its storm \citep{Nimmo2023-cz}, FRB~20200120E follows a shallow cumulative index of $\sim1$ \citep{Zhang2024-bs}. Other active repeaters also have energy distributions that flatten at high energies \citep{Kirsten2024-bj, Ould-Boukattine2026-ii}.

Our brightest GP, of 576\,Jy\,$\mu$s at 3.5\,kpc \citep{Manchester2005-vc}, has an isotropic-equivalent spectral energy of $4\pi d^{2}F \approx 8\times10^{18}$\,erg\,Hz$^{-1}$, about $7\times10^{4}$ times less than the faintest burst of FRB~20200120E \citep{Nimmo2023-cz} and $6\times10^{7}$ times less than its brightest \citep{Zhang2024-bs}. To put this gap into perspective, GREENBURST would detect this GP only out to $\sim 10$\,kpc, yet it has recorded bursts from FRB~20200120E at 3.6\,Mpc \citep{Kania2026-nz}. Since our data do not constrain the power law index beyond our brightest GP, we examine three extrapolation scenarios in Appendix~\ref{app:extrap}. Using our measured index, PSR~B1937+21 would emit a pulse as energetic as the faintest burst of FRB~20200120E once every $\sim 2.5\times10^{12}$\,yr. With the index of \citet{McKee2018-sb}, it would be once every $\sim10^{8}$\,yr. Even with an index of 1.4, one such pulse would be emitted every $\sim 4\times10^{4}$\,yr. Each of these wait times far exceeds $\sim$1\,hr which is the time between bursts of FRB~20200120E in its active epochs \citep{Nimmo2023-cz}. Propagation effects cannot help bridge this gap either. Interstellar scintillation amplifies pulses by factors of a few, as it does for PSR~J1944+0907 (Section~\ref{sec:1944}). Plasma lenses in the eclipsing binary PSR~B1957+20 can magnify pulses by up to 70--80 \citep{Main2018-tc}, still three orders of magnitude short of $7\times10^{4}$.

To check whether the large number of MSPs could help overcome the difficultly due to the rarity of such pulses, we conduct a simple counting exercise. The Updated Nearby Galaxy Catalog lists 869 galaxies within about 11\,Mpc \citep{Karachentsev2013-bm}. The population synthesis of \citet{Tabassum2025-ad} predicts that $\sim 40\,000$ MSPs in the Milky Way beam towards us. Suppose that each of these galaxies held as many, and that one MSP in 87 emitted GPs like PSR~B1937+21, as in our sample. The galaxies would then contain $3.5\times10^{7}$ MSPs beaming towards us and $4\times10^{5}$ GP emitters. We compare their GPs with the FRBs above 3.44\,\jyms, which arrive at $2.1\times10^{3}$ per day over the whole sky \citep{Jankowski2023-xy}. These FRBs come from beyond the Local Group. We consider a scenario highly favorable to MSPs by placing all 869 galaxies at 1\,Mpc, just outside the Local Group and closer than any known FRB host. At that distance, a GP must have $5\times10^{5}$ times the energy of our brightest detected GP to exceed 3.44 \,\jyms. Even with the flattest index, PSR~B1937+21 would emit such a GP once every $\sim 6\times10^{5}$\,yr, so all the emitters together would produce approximately one every 1.4 years (Appendix~\ref{app:galaxies}). More distant galaxies do not change this. Each tenfold step in distance brings a thousand times as many galaxies. A GP must then be a hundred times more energetic, however, which PSR~B1937+21 manages $100^{1.4} \sim 600$ times less often even with the flattest index. Each step therefore adds at most 1.6 times as many detectable GPs as the one before. All galaxies out to the most distant FRB known, at $z = 2.15$ \citep{Caleb2026-mf}, would produce at most $\sim$5 detectable GPs per year, which is less than ten times the rate expected from galaxies within 11\,Mpc. MSPs thus fall short of the FRB rate by more than five orders of magnitude. If we assume the steeper power law index inferred from our data, the rate shortfall is about fifteen orders of magnitude. For these indices, the number of detectable GPs also falls with each step in distance, so that even if GPs were somehow frequent enough, most would come from the nearest galaxies. However, the FRB hosts studied by \citet{Gordon2023-of} lie at $z \sim 0.03$--0.5 (0.15--2\,Gpc).

We note that each assumption in the above accounting favors MSPs. The galaxies found since the 869 of \citet{Karachentsev2013-bm} come mainly from searches of the DESI Legacy Imaging Surveys for faint dwarfs \citep{Karachentsev2025-aq}, so we keep the 869. About 90\% of the more than 1500 galaxies now known in the Local Volume are dwarfs fainter than the Large Magellanic Cloud, and only $\sim$150 are at least as luminous \citep{Karachentsev2025-aq}. Such dwarfs would contain fewer MSPs than the Milky Way, because MSPs evolve from low-mass X-ray binaries, whose number in a galaxy scales with its stellar mass \citep{Gilfanov2004-sn}. Counting each of the 869 galaxies as a Milky Way therefore overestimates their MSPs. One MSP in 87 is also an overestimate, since our sample consists of MSPs that are bright and interesting enough to be observed regularly, rather than a random sample from the Galaxy. If one MSP in 87 emitted GPs like PSR~B1937+21, about 11 of the $\sim 1000$ MSPs that this synthesis places closer to the Sun than PSR~B1937+21 would be expected to also emit GPs (Appendix~\ref{app:milkyway}). The nearest would lie within $\sim 1$\,kpc. From there, its mean flux density would be $\sim 11$ times that of PSR~B1937+21 in periodicity searches. Once found, such an MSP would emit GPs above our detection limit at least every $\sim 20$ minutes, each with an \SN{} above $\sim 100$ in observations like ours, so its odds of detection would be high. No such MSP is known, so MSPs like PSR~B1937+21 are at least 4 times rarer than we assumed, at 95\% confidence.

MSPs could still emit FRBs if, rather than emitting brighter GPs, they occasionally entered active states like those of FRB~20200120E. Three lines of evidence limit this possibility.
\begin{enumerate}
\item Our survey shows that Galactic MSPs could only spend a short time in such states. From an MSP within 10\,kpc, even the faintest burst of FRB~20200120E would arrive with $\sim 5\times10^{6}$\,Jy\,$\mu$s, which is $\sim10^{4}$ times our brightest pulse. Hence, we would have detected every burst from such a source. The burst rate of FRB~20200120E also varies a lot, from none in most observations to 53 bursts in 40 minutes during a storm \citep{Nimmo2023-cz}. It averages at about one per hour. If every MSP spent a fraction $\delta$ of its time in a state emitting one burst per hour, our $T_{\rm tot} = 1700$\,hr spent observing 87 MSPs would have about $\delta\,T_{\rm tot}$ bursts. Our non-detection of even one such burst limits $\delta$ to $\sim 2\times10^{-3}$ at a 95\% confidence limit. This is within the $\delta \sim 10^{-4}$ limit that \citet{Kremer2021-qp} found. However, it only applies to states that last less than the month between our observations. States that last longer than a year would be sampled only once per MSP and could result in a $\delta$ of a few percent (Appendix~\ref{app:duty}).

\item MSPs in active states could supply only nearby FRBs. Even the brightest burst of FRB~20200120E, with a fluence of 30\,\jyms{} at 3.6\,Mpc \citep{Zhang2024-bs}, would fall below 3.44\,\jyms{} beyond $\sim 11$\,Mpc (Appendix~\ref{app:frb}). The FRB hosts studied by \citet{Gordon2023-of} are at distances ten times greater. Therefore, active MSPs could supply at most a local minority of FRBs, to which FRB~20200120E might belong.

\item Globular clusters host many MSPs, and also the FRB~20200120E. \citet{Paine2026-vm} searched five massive elliptical galaxies whose globular clusters were predicted to host sources like FRB~20200120E by \citet{Kremer2023-jy}. They did not find any FRB that could be traced to those galaxies. Those galaxies lie 2.6--4.7 times farther away than M81, so a burst like the ones from FRB~20200120E would arrive 7--22 times fainter. From these distances, only 3 of the 74 published bursts of FRB~20200120E would have exceeded the GREENBURST limit of 0.47\,\jyms{} \citep{Paine2026-vm}. The search was therefore sensitive only to the brightest bursts. \citet{Ho2026-gj} observed M49 with FAST for 8.4\,hr, down to 16.5\,mJy\,ms for a 1\,ms burst. Many bursts of FRB~20200120E are much narrower than 1\,ms. A narrower burst needs less fluence to be detected. From M49, at 16.7\,Mpc, FAST would have detected about half of the published bursts with measured widths (31 of 58). Yet \citet{Ho2026-gj} found no bursts either. Sources with bursts weaker or rarer than those from FRB~20200120E could still be missed by both searches, but they would supply even fewer FRBs. \citet{Paine2026-vm} concluded that FRB~20200120E may be an outlier rather than typical of sources in globular clusters, and \citet{Ho2026-gj} suggested that it may represent a rare or short-lived phase.
\end{enumerate}

Therefore, our results strengthen the conclusion of \citet{Van_Ruiten2026-gv}. The GPs of the emitter with the strongest magnetic field at the light cylinder, PSR~B1937+21, follow a steep power law up to the brightest pulse we detect. The brightest pulse is also $\sim10^{5}$ times fainter than the faintest burst of FRB~20200120E. Neither propagation nor the number of MSPs in other galaxies can bridge this gap. MSPs could produce FRBs only in active states, which our survey limits to $\sim 2\times10^{-3}$ of their time, unless such states last for longer than a year. Even in such states, MSPs would produce only nearby FRBs and none were detected in the massive elliptical galaxies searched by \citet{Paine2026-vm} and \citet{Ho2026-gj}. If FRB~20200120E is an MSP, its bursts must come from an emission process, or a type of MSP, without a known Galactic counterpart. Longer monitoring of PSR~B1937+21, which GREENBURST continues to do, would test whether a flatter component in the energy distribution of GPs exists at rates below our current lowest of $\sim 1/55$\,hr$^{-1}$.

\section{Conclusions} \label{sec:conc}

We have presented results from a commensal single-pulse census of Galactic millisecond pulsars using the GREENBURST system on the Green Bank Telescope. Over seven years of operation, GREENBURST observed 87 Galactic MSPs at L-band for a total time of 1700 hr, with a median time of 23.5\,hr per source. Our primary conclusions are as follows:
\begin{itemize}
    \item SPs were detected from four MSPs: B1937+21, J1944+0907, J1918--0642 and J2214+3000, as well as from the double pulsar PSR~J0737--3039A. For PSR~J2214+3000, this constitutes the first reported detection of an SP from this source. The low detection fraction (4 out of 87 MSPs) underscores the rarity of detectable SPs among the MSP population.
    \item For PSR~B1937+21, both power law and log-normal distributions provide satisfactory descriptions of the signal-to-noise ratios of the detected pulses. Physical arguments confirm that our sample consists of GPs rather than the bright tail of normal single-pulse emission. The measured power law index is consistent with the high-energy end of published GP energy distributions and does not require a distinct pulse population.
    \item PSR~J1944+0907 exhibits exceptionally bright pulses concentrated in only 3 of 50 days observed. The clustering is inconsistent with a constant detection rate. We show that the steep upper tail of the pulse-energy distribution combined with interstellar scintillation gains of 1.8--2.6 can account for the observed rate amplifications. The detected pulses are therefore consistent with normal SPs rather than GPs.
    \item PSR~J1918--0642 resembles PSR~J1944+0907. Its six pulses fell in only 4 of 73 days observed, and three of them arrived within 17\,min of each other. For a tail as steep as that of PSR~J1944+0907, a scintillation gain of $\sim$2 suffices to explain this clustering. A tail as shallow as that of GPs would need a gain of at least 4, beyond the largest gain expected in those observations. Its pulses are therefore also consistent with normal SPs.
    \item PSR~J2214+3000 had one pulse detected across the 54 days it was observed. Even after allowing for the largest scintillation gain expected in those observations, the pulse had at least 8 times the mean pulse energy. Plasma lensing in its binary is also unlikely, since the pulsar does not eclipse and the pulse arrived far from superior conjunction. Its radio and $\gamma$-ray peaks are nearly aligned, and its radio emission likely arises near the light cylinder. Both properties are shared by known GP emitters. We therefore propose PSR~J2214+3000 as a GP candidate.
    \item For the remaining 83 MSPs with no detected SPs, we place 95\% confidence upper limits on single-pulse emission rates above a minimum detectable fluence ($R_{\rm UL}$), assuming pulse detection is a Poisson process. Expressed in units of the mean pulse fluence, the minimum detectable fluence is the threshold ratio $g$ which we calculate for 52 MSPs with a cataloged L-band flux density. We use $R_{\rm UL}$ and $g$ together to constrain the width of the pulse-energy distribution for 39 of those. A wide log-normal distribution ($\sigma = 1$) is ruled out for most of them. The tightest widths constrained are in the range $\sigma \sim 0.3$--0.5, which is also where measured widths of MSP SP distributions lie. A normal distribution with a modulation index of up to 0.5, in contrast, is consistent with every non-detection.
    \item Our observations place strong constraints on models linking MSP GP emitters to the FRB population. The giant pulses of PSR~B1937+21 follow a steep, unbroken power law up to our brightest detected event, which is $\sim10^5$ times less energetic than the faintest known burst of FRB~20200120E. Neither interstellar scintillation nor the collective contribution of MSPs across the local galaxy population can bridge this gap. MSPs could produce FRBs only through rare active states, which we limit to no more than $\sim2\times10^{-3}$ of their time at 95\% confidence. Such states would produce only nearby FRBs inconsistent with the known host galaxy distribution.
\end{itemize}
Future work will benefit from continued monitoring of the MSP population with GREENBURST and other instruments to extend the total exposure time and lower the effective rate limits for non-detections. Sensitivity matters even more. Near our thresholds, a factor $k$ in sensitivity is worth at least $\sim k^4$ in exposure, so the MSPs with the smallest $g$ are the best targets. Our pipeline discards candidates with DM $< 20$\,pc\,cm$^{-3}$, so MSPs at these DMs need a separate search. These include several of the nearest MSPs. Higher time resolution follow-up of detected SPs, particularly for PSR~B1937+21, would allow phase-resolved studies. These could include searches for GMPs, which our 256\,$\mu$s sampling cannot resolve. Such follow-up would also permit comparison of the intrinsic pulse-energy distribution with those measured at other frequencies. Similar observations could test the candidacy of PSR~J2214+3000, since GPs from its light-cylinder components should be narrow and aligned with its $\gamma$-ray peaks. In a subsequent study, we plan to extend this census to include globular cluster MSPs observed by GREENBURST which should provide a more complete picture of the MSP single-pulse population and its relationship to the broader transient radio sky.

\startlongtable
\begin{deluxetable*}{lcccccccccc}
\tablecolumns{11}
\tablecaption{Properties and observational parameters for the 87 Galactic MSPs observed by GREENBURST. From left to right, we list the pulsar name, spin period ($P$), dispersion measure (DM), pulse width at 50\% of peak ($W_{50}$), magnetic field at the light cylinder ($B_{\rm LC}$), mean fluence per rotation ($\langle F\rangle = S_{1400}P$), total observing time ($T_{\rm obs}$), number of days observed ($N_{\rm days}$), minimum detectable one-sample fluence ($F_{\rm lim}$), 95\% confidence upper limit on the single-pulse rate ($R_{\rm UL}$), and the fluence-limit ratio ($g = F_{\rm lim}/\langle F\rangle$). Pulsars with detected single pulses are shown in bold. The symbol * indicates an unavailable value. $B_{\rm LC}$ uses the period derivative corrected for the Shklovskii effect; where no proper motion or DM-independent distance is available, it uses the observed period derivative and is an upper limit. For pulsars in bold, $R_{\rm UL}$ is the measured pulse rate rather than an upper limit. At the end of the table, the same information is provided for the three DNS binary pulsars that were observed.
\label{tab:table}}
\tablehead{
\colhead{PSR} & \colhead{$P$} & \colhead{DM} & \colhead{$W_{50}$} & \colhead{$B_{\rm LC}$} & \colhead{$\langle F\rangle$} & \colhead{$T_{\rm obs}$} & \colhead{$N_{\rm days}$} & \colhead{$F_{\rm lim}$} & \colhead{$R_{\rm UL}$} & \colhead{$g$} \\
\colhead{} & \colhead{(ms)} & \colhead{(pc\,cm$^{-3}$)} & \colhead{(ms)} & \colhead{(T)} & \colhead{(Jy\,$\mu$s)} & \colhead{(h)} & \colhead{} & \colhead{(Jy\,$\mu$s)} & \colhead{(h$^{-1}$)} & \colhead{}
}
\startdata
J0102+4839 & 2.96 & 53.5 & * & $<6.5$ & * & 0.0592 & 1 & 33.87 & 50.63 & * \\
J0212+5321 & 2.11 & 25.7 & 0.18 & * & * & 21.4 & 8 & 34.24 & 0.14 & * \\
J0218+4232 & 2.32 & 61.3 & 1.03 & 31.0 & 2.09 & 16.7 & 14 & 34.21 & 0.18 & 16 \\
J0248+4230 & 2.60 & 48.3 & * & $<11.0$ & * & 3.49 & 2 & 34.08 & 0.86 & * \\
J0312$-$0921 & 3.70 & 20.5 & * & $<4.9$ & * & 4.07 & 3 & 32.85 & 0.74 & * \\
J0337+1715 & 2.73 & 21.3 & 0.70 & 9.8 & * & 170 & 79 & 33.52 & 0.02 & * \\
J0340+4130 & 3.30 & 49.6 & 0.20 & $<3.9$ & 1.65 & 32.7 & 71 & 34.12 & 0.09 & 21 \\
J0406+3039 & 2.61 & 49.4 & * & $<7.6$ & * & 24.6 & 48 & 33.58 & 0.12 & * \\
J0418+6635 & 2.91 & 77.6 & * & $<7.4$ & * & 3.40 & 4 & 34.37 & 0.88 & * \\
J0447+2447 & 3.00 & 32.9 & * & $<5.3$ & 1.11 & 0.0481 & 4 & 33.93 & 62.34 & 31 \\
J0509+0856 & 4.06 & 38.3 & * & $<1.8$ & 5.96 & 25.1 & 49 & 33.57 & 0.12 & 5.6 \\
J0605+3757 & 2.73 & 20.9 & 0.40 & $<5.1$ & * & 10.8 & 27 & 33.76 & 0.28 & * \\
J0610$-$2100 & 3.86 & 60.7 & 0.57 & 2.8 & 2.51 & 39.3 & 71 & 33.21 & 0.08 & 13 \\
J0613$-$0200 & 3.06 & 38.8 & 0.46 & 5.3 & 6.89 & 33.6 & 74 & 33.62 & 0.09 & 4.9 \\
J0614$-$3329 & 3.15 & 37.1 & 0.36 & 6.9 & 2.14 & 42.5 & 71 & 32.87 & 0.07 & 15 \\
J0640$-$0139 & 3.46 & 150.0 & * & $<9.1$ & * & 0.0578 & 2 & 34.36 & 51.85 & * \\
J0653+4706 & 4.76 & 25.5 & 0.30 & $<2.7$ & * & 4.17 & 13 & 33.61 & 0.72 & * \\
J0732+2314 & 4.09 & 44.7 & 1.80 & $<2.1$ & 2.99 & 25.0 & 52 & 33.37 & 0.12 & 11 \\
J0751+1807 & 3.48 & 30.2 & 0.70 & 3.4 & 4.70 & 24.5 & 52 & 33.47 & 0.12 & 7.1 \\
J0838$-$2827 & 3.62 & 80.7 & * & $<3.8$ & * & 1.95 & 4 & 33.69 & 1.53 & * \\
J0843+67 & 2.85 & 20.7 & * & * & * & 4.16 & 9 & 33.36 & 0.72 & * \\
J0931$-$1902 & 4.64 & 41.5 & 0.45 & $<1.2$ & 2.41 & 40.9 & 70 & 33.19 & 0.07 & 14 \\
J1012$-$4235 & 3.10 & 71.7 & * & $<4.4$ & 0.80 & 30.3 & 65 & 33.49 & 0.10 & 42 \\
J1544+4937 & 2.16 & 23.2 & 0.10 & $<7.1$ & * & 0.221 & 4 & 33.18 & 13.58 & * \\
J1552+5437 & 2.43 & 22.9 & * & $<5.3$ & * & 0.0892 & 3 & 33.32 & 33.60 & * \\
J1600$-$3053 & 3.60 & 52.3 & 0.09 & 3.5 & 8.78 & 38.7 & 71 & 35.00 & 0.08 & 4.0 \\
J1614$-$2230 & 3.15 & 34.5 & 0.30 & 3.3 & 3.59 & 40.5 & 79 & 35.05 & 0.07 & 9.8 \\
J1643$-$1224 & 4.62 & 62.4 & 0.30 & 2.7 & 17.47 & 43.3 & 78 & 34.59 & 0.07 & 2.0 \\
J1705$-$1903 & 2.48 & 57.5 & * & * & 1.43 & 26.6 & 47 & 35.78 & 0.11 & 25 \\
J1719$-$1438 & 5.79 & 36.8 & 0.30 & $<1.0$ & 2.49 & 38.2 & 76 & 35.76 & 0.08 & 14 \\
J1738+0333 & 5.85 & 33.8 & 0.50 & 1.7 & 1.99 & 25.3 & 52 & 35.97 & 0.12 & 18 \\
J1740$-$28 & 15.41 & 317.0 & * & $<5.3$ & * & 3.06 & 5 & 54.83 & 0.98 & * \\
J1740$-$2805 & 7.51 & 330.0 & * & $<2.1$ & * & 3.06 & 2 & 54.83 & 0.98 & * \\
J1741+1351 & 3.75 & 24.2 & 0.20 & 5.7 & 1.09 & 25.8 & 49 & 34.93 & 0.12 & 32 \\
J1744$-$2424 & 11.76 & 196.8 & * & * & * & 0.0500 & 3 & 46.10 & 59.91 & * \\
J1745+1017 & 2.65 & 24.0 & 0.30 & $<4.2$ & 1.35 & 25.7 & 49 & 36.17 & 0.12 & 27 \\
J1747$-$4036 & 1.65 & 152.9 & * & $<30.4$ & 2.48 & 37.5 & 72 & 37.88 & 0.08 & 15 \\
J1751$-$2737 & 2.23 & 260.0 & 0.55 & * & * & 0.0608 & 2 & 73.89 & 49.24 & * \\
J1751$-$2857 & 3.91 & 42.8 & 0.25 & $<3.2$ & 1.80 & 35.3 & 74 & 62.73 & 0.08 & 35 \\
J1802$-$2124 & 12.65 & 149.6 & 0.37 & 0.4 & 9.28 & 38.0 & 76 & 61.43 & 0.08 & 6.6 \\
J1810$-$0623 & 4.55 & 24.4 & 1.20 & $<1.0$ & 0.32 & 21.8 & 7 & 39.42 & 0.14 & 120 \\
J1811$-$2405 & 2.66 & 60.6 & 0.11 & 9.4 & 3.54 & 36.8 & 74 & 46.22 & 0.08 & 13 \\
J1811$-$3206 & 5.46 & 140.3 & * & * & * & 0.597 & 1 & 40.28 & 5.02 & * \\
J1832$-$0836 & 2.72 & 28.2 & 0.06 & 2.5 & 2.50 & 39.4 & 72 & 61.02 & 0.08 & 24 \\
J1833$-$3840 & 1.87 & 78.7 & * & $<25.8$ & 0.71 & 1.11 & 2 & 35.47 & 2.69 & 50 \\
J1837+03 & 10.70 & 115.7 & * & * & * & 0.0944 & 2 & 38.69 & 31.72 & * \\
J1838+1507 & 3.82 & 54.8 & * & * & 1.38 & 0.0861 & 1 & 35.90 & 34.79 & 26 \\
J1840+03 & 5.83 & 80.8 & * & * & * & 0.704 & 1 & 39.24 & 4.26 & * \\
J1840$-$09 & 3.09 & 169.0 & 1.70 & * & 0.80 & 0.0483 & 3 & 45.22 & 61.98 & 56 \\
J1843$-$1113 & 1.85 & 60.0 & 0.25 & 19.4 & 0.18 & 36.5 & 76 & 40.98 & 0.08 & 220 \\
J1847+01 & 3.46 & 20.1 & 0.20 & * & * & 0.111 & 4 & 44.98 & 26.96 & * \\
J1849+0304 & 1.79 & 146.7 & * & * & 0.51 & 0.0336 & 1 & 43.57 & 89.13 & 86 \\
J1850+0242 & 4.48 & 540.1 & 0.97 & $<8.7$ & * & 3.02 & 4 & 44.92 & 0.99 & * \\
J1852$-$1310 & 4.31 & 45.0 & * & $<2.4$ & * & 13.2 & 26 & 38.11 & 0.23 & * \\
J1853+1303 & 4.09 & 30.6 & 0.60 & 2.5 & 2.05 & 31.8 & 51 & 37.58 & 0.09 & 18 \\
J1903+0327 & 2.15 & 297.5 & 0.30 & 18.0 & 1.29 & 32.0 & 54 & 45.17 & 0.09 & 35 \\
J1908+2105 & 2.56 & 61.9 & * & $<10.3$ & * & 4.06 & 7 & 35.49 & 0.74 & * \\
J1910+1256 & 4.98 & 38.1 & 0.20 & 1.5 & 3.29 & 24.9 & 51 & 40.16 & 0.12 & 12 \\
J1911+1347 & 4.63 & 31.0 & 0.30 & 2.6 & 4.16 & 24.7 & 52 & 40.10 & 0.12 & 9.6 \\
J1911$-$1114 & 3.63 & 31.0 & 0.18 & $<4.3$ & 3.63 & 28.0 & 53 & 36.67 & 0.11 & 10 \\
\textbf{J1918$-$0642} & 7.65 & 26.6 & 0.66 & 0.9 & 4.43 & 35.4 & 73 & 36.22 & 0.17 & 8.2 \\
J1919+04 & 3.96 & 142.8 & * & * & * & 1.36 & 1 & 40.19 & 2.21 & * \\
J1935+1726 & 4.20 & 61.6 & 0.70 & * & 2.86 & 0.406 & 5 & 38.56 & 7.37 & 14 \\
J1936+13 & 4.34 & 168.0 & * & * & * & 4.31 & 3 & 36.40 & 0.69 & * \\
\textbf{B1937+21} & 1.56 & 71.0 & * & 98.5 & 21.65 & 55.2 & 99 & 38.17 & 4.24 & 1.8 \\
\textbf{J1944+0907} & 5.19 & 24.4 & 1.50 & $<2.0$ & 10.89 & 27.9 & 50 & 36.20 & 0.86 & 3.3 \\
J1944+16 & 2.43 & 170.9 & * & * & * & 0.567 & 1 & 35.71 & 5.29 & * \\
J1946+3417 & 3.17 & 110.2 & 0.30 & $<2.9$ & 2.85 & 26.3 & 50 & 35.25 & 0.11 & 12 \\
J1952+2630 & 20.73 & 315.3 & 1.30 & $<1.0$ & 1.76 & 2.26 & 3 & 37.36 & 1.32 & 21 \\
J1955+2908 & 6.13 & 104.5 & 0.70 & $<1.7$ & 6.01 & 0.598 & 6 & 37.01 & 5.01 & 6.2 \\
J1959+2048 & 1.61 & 29.1 & 1.10 & 30.5 & 0.47 & 0.530 & 3 & 34.93 & 5.65 & 75 \\
J2010$-$1323 & 5.22 & 22.2 & 0.28 & $<1.0$ & 3.66 & 39.5 & 72 & 33.71 & 0.08 & 9.2 \\
J2017+0603 & 2.90 & 23.9 & 0.10 & $<5.8$ & 0.52 & 26.1 & 53 & 34.35 & 0.11 & 66 \\
J2022+2534 & 2.65 & 53.7 & 0.49 & $<6.3$ & * & 27.1 & 52 & 34.88 & 0.11 & * \\
J2023+2853 & 11.33 & 22.7 & 0.40 & * & 1.82 & 0.140 & 1 & 35.48 & 21.40 & 19 \\
J2033+1734 & 5.95 & 25.1 & 0.20 & $<1.1$ & 1.65 & 27.2 & 51 & 33.91 & 0.11 & 21 \\
J2035+3655 & 24.56 & 136.8 & 0.68 & $<0.3$ & * & 0.138 & 4 & 37.40 & 21.79 & * \\
J2039$-$3616 & 3.28 & 24.0 & 0.27 & $<4.3$ & 1.64 & 35.9 & 69 & 33.66 & 0.08 & 21 \\
J2043+1711 & 2.38 & 20.7 & 0.20 & 6.7 & 0.29 & 24.7 & 47 & 33.97 & 0.12 & 120 \\
J2052+1219 & 1.99 & 42.0 & * & $<13.6$ & * & 0.515 & 4 & 33.78 & 5.81 & * \\
J2117+4622 & 4.95 & 193.6 & * & * & 0.11 & 0.0653 & 3 & 35.35 & 45.89 & 330 \\
J2150$-$0326 & 3.51 & 20.7 & 0.24 & $<3.6$ & 1.69 & 35.6 & 72 & 33.35 & 0.08 & 20 \\
J2205+6012 & 2.42 & 157.6 & 0.04 & $<14.3$ & 1.18 & 11.8 & 28 & 35.83 & 0.25 & 30 \\
\textbf{J2214+3000} & 3.12 & 22.6 & 0.30 & 6.0 & 1.65 & 23.5 & 54 & 33.64 & 0.04 & 20 \\
J2215+5135 & 2.61 & 69.2 & 0.10 & $<15.3$ & 0.37 & 3.60 & 7 & 34.70 & 0.83 & 95 \\
J2229+2643 & 2.98 & 22.7 & 0.50 & $<2.3$ & 2.38 & 26.0 & 57 & 33.53 & 0.12 & 14 \\
J2317+1439 & 3.45 & 21.9 & 0.40 & 2.0 & 2.07 & 24.0 & 59 & 33.30 & 0.13 & 16 \\
\cutinhead{DNS Binary Pulsars}
\textbf{J0737$-$3039A} & 22.70 & 48.9 & 14.30 & 0.5 & 69.46 & 92.0 & 20 & 33.92 & 0.22 & 0.49 \\
J1757$-$1854 & 21.50 & 378.2 & 0.70 & $<0.7$ & 3.05 & 141 & 38 & 44.62 & 0.02 & 15 \\
J1946+2052 & 16.96 & 93.9 & * & $<0.8$ & 1.05 & 4.19 & 3 & 36.51 & 0.71 & 35 
\enddata
\end{deluxetable*}

\begin{acknowledgments}
The Green Bank Observatory is a facility of the National Science Foundation operated under cooperative agreement by Associated Universities, Inc. GREENBURST operations have been supported by NSF Astronomy and Astrophysics awards 1616042 and 2406570. S.T. and D.R.L. acknowledge support from NSF award 2307581. S.P. and D.R.L. acknowledge support from NSF award 2406570. S.S. and K.E.H. are WVU Ruby Doctoral Fellows. M.F. acknowledges support from the WV Space Grant Consortium. G.D. acknowledges support from NSF grant 2108673.
\end{acknowledgments}

\vspace{5mm}
\facilities{GBT}

\software{Heimdall \citep{Barsdell2024-kk},
          jess \citep{Kania2026-gk},
          FETCH \citep{Agarwal2020-ef},
          psrqpy \citep{Pitkin2018-vr},
          PyGDSM \citep{2016ascl.soft03013P},
          NumPyro \citep{Phan2019-df},
          Astropy \citep{The-Astropy-Collaboration2013-rh, The-Astropy-Collaboration2018-np, The-Astropy-Collaboration2022-yz},
          NumPy \citep{Harris2020-uq},
          SciPy \citep{Virtanen2020-pr},
          Matplotlib \citep{Hunter2007-yo},
          pandas \citep{McKinney2010-xy},
          smplotlib \citep{Li2023-gl},
          JAX \citep{Bradbury2018-gi}}

\clearpage
\appendix

\section{Calculations for the comparison with FRBs}
\label{app:frb}

A pulse of fluence $F$ from a distance $d$ has the isotropic-equivalent spectral energy,
\begin{equation}
E = 4\pi d^{2} F,
\label{eq:energy}
\end{equation}
which represents the energy per unit frequency that the source would emit if it radiated equally in all directions. For PSR~B1937+21, our brightest GP with $F_{\rm B} = 576$\,Jy\,$\mu$s at $d = 3.5$\,kpc has $E_{\rm B} = 8.4\times10^{18}$\,erg\,Hz$^{-1}$ \citep{Manchester2005-vc}. At the 3.6\,Mpc of FRB~20200120E, its faintest and brightest bursts, of 0.04\,\jyms{} \citep{Nimmo2023-cz} and 30\,\jyms{} \citep{Zhang2024-bs}, have $6.2\times10^{23}$ and $4.7\times10^{26}$\,erg\,Hz$^{-1}$, or $7.3\times10^{4}$ and $5.5\times10^{7}$ times $E_{\rm B}$. For a fixed energy and width, both the fluence and the \SN{} of a pulse fall as $d^{-2}$. Our brightest GP, with $s = 60.4$, would therefore stay above our limit of $s = 8$ out to $3.5\,{\rm kpc}\times(60.4/8)^{1/2} = 9.6$\,kpc, and the brightest burst of FRB~20200120E would stay above 3.44\,\jyms{} out to $3.6\,{\rm Mpc}\times(30/3.44)^{1/2} = 10.6$\,Mpc.

\subsection{Extrapolating the GP energy distribution}
\label{app:extrap}

For PSR~B1937+21, our 182 GPs above $s_{\min} = 9$ in $T = 55.2$\,hr follow $N(>s) = 182\,(s/s_{\min})^{-\alpha}$ with $\alpha = 2.97$, which predicts one pulse above $s = 52$ and 0.65 above $s = 60$. Anchoring the rate $1/T$ at our brightest GP rather than at $s = 52$ therefore favors the MSP hypothesis. Above $F_{\rm B}$ our data do not constrain the index, so we let it change to $\alpha_{\rm b}$, and GPs above a fluence $F > F_{\rm B}$ occur at a rate,
\begin{equation}
R(>F) = \frac{1}{T}\left(\frac{F}{F_{\rm B}}\right)^{-\alpha_{\rm b}}.
\label{eq:extrap}
\end{equation}
Equation~(\ref{eq:extrap}) is normalized so that, at $F = F_{\rm B}$, it gives one pulse per $T$, the SP as bright as $F_{\rm B}$ that we detected in $T = 55.2$\,hr. Every factor of 10 in fluence above $F_{\rm B}$ then lowers the rate by a factor of $10^{\alpha_{\rm b}}$. The mean wait for a pulse above $F$ is the inverse of this rate,
\begin{equation}
t_{\rm w}(F) = \frac{1}{R(>F)} = T\left(\frac{F}{F_{\rm B}}\right)^{\alpha_{\rm b}}.
\label{eq:wait}
\end{equation}
To compare with FRB~20200120E, we move its faintest burst to the distance of PSR~B1937+21. By Equation~(\ref{eq:energy}), a burst of fixed energy has $F \propto d^{-2}$, so the burst of 0.04\,\jyms{} at 3.6\,Mpc would arrive from 3.5\,kpc with $40\,{\rm Jy\,\mu s}\times(3.6\,{\rm Mpc}/3.5\,{\rm kpc})^{2} = 4.2\times10^{7}$\,Jy\,$\mu$s, so that $F/F_{\rm B} = 4.2\times10^{7}/576 = 7.3\times10^{4}$. Raising this to $\alpha_{\rm b} = 3.0$ (our index, rounded), 2.1 and 1.4 gives $4.0\times10^{14}$, $1.7\times10^{10}$ and $6.5\times10^{6}$, and multiplying by $T$ gives wait times of $2.5\times10^{12}$, $1.0\times10^{8}$ and $4.1\times10^{4}$\,yr, respectively. These wait times exceed the $\sim$1\,hr between bursts of FRB~20200120E during active epochs \citep{Nimmo2023-cz} by at least nine orders of magnitude. A flatter index below $F_{\rm B}$ is also not supported by our observations.

\subsection{GP emitters in other galaxies}
\label{app:galaxies}

The Updated Nearby Galaxy Catalog lists $N_{\rm gal} = 869$ galaxies with distances within 11\,Mpc or velocities below 600\,km\,s$^{-1}$ relative to the Local Group \citep{Karachentsev2013-bm}. The population synthesis of \citet{Tabassum2025-ad} predicts that $N_{\rm MSP} \sim 40\,000$ MSPs in the Milky Way beam towards us. Assuming each galaxy has the same number of MSPs, we get $N_{\rm gal}N_{\rm MSP} = 3.5\times10^{7}$ such MSPs. From those, a fraction $f_{\rm GP} = 1/87$, or $N_{\rm GP} = 4.0\times10^{5}$, emit GPs like those of PSR~B1937+21. We compare these GPs with the FRBs that MeerTRAP detects above its fluence completeness limit of $F_{\rm lim} = 3.44$~\jyms{} at 1.28\,GHz, for which \citet{Jankowski2023-xy} measure an all-sky rate of $2.1\times10^{3}$\,sky$^{-1}$\,day$^{-1}$, or $7.7\times10^{5}$\,yr$^{-1}$. We can compare the two rates by only counting GPs above a common fluence threshold. Equation~(\ref{eq:extrap}) gives the rate of GPs in terms of their fluence $F$ as seen from 3.5\,kpc, the distance of PSR~B1937+21. By Equation~(\ref{eq:energy}), an emitter at another distance $d$ appears $(3.5\,{\rm kpc}/d)^{2}$ times as bright, so one of its GPs arrives above $F_{\rm lim}$ only if, seen from 3.5\,kpc, it would have had a fluence of at least
\begin{equation}
F_{\rm need} = F_{\rm lim}\left(\frac{d}{3.5\,{\rm kpc}}\right)^{2}.
\label{eq:fneed}
\end{equation}
Our brightest GP, with $F_{\rm B} = 576$\,Jy\,$\mu$s, meets this requirement out to $d_{\rm br} = 3.5\,{\rm kpc}\times(F_{\rm B}/F_{\rm lim})^{1/2} = 3.5\,{\rm kpc}\times(0.576/3.44)^{1/2} = 1.43$\,kpc, the distance from which it would arrive with exactly $F_{\rm lim}$. Measured in units of $F_{\rm B}$, Equation~(\ref{eq:fneed}) then reads $F_{\rm need}/F_{\rm B} = (d/d_{\rm br})^{2}$. Substituting $F/F_{\rm B} = (d/d_{\rm br})^{2}$ into Equation~(\ref{eq:extrap}), one emitter at $d$ produces GPs above $F_{\rm lim}$ at a rate $T^{-1}(d/d_{\rm br})^{-2\alpha_{\rm b}}$, where the exponent doubles because fluence falls as the square of distance. Let $N$ be the number of GPs that arrive at Earth above $F_{\rm lim}$ from $N_{\rm GP}$ emitters, all at a distance $d$, so that $N$ counts pulses, not emitters. These GPs arrive at a rate,
\begin{equation}
\dot N(d) \equiv \frac{{\rm d}N}{{\rm d}t} = \frac{N_{\rm GP}}{T}\left(\frac{d}{d_{\rm br}}\right)^{-2\alpha_{\rm b}}.
\label{eq:ndot}
\end{equation}
A survey observing the complete sky above $F_{\rm lim}$ would detect all of them. At $d = d_{\rm br}$, each emitter produces one GP above $F_{\rm lim}$ per $T$, the rate at which PSR~B1937+21 emitted our brightest GP. FRBs come from beyond the Local Group, and galaxies outside it are farther than $\sim 1$\,Mpc, so placing all $N_{\rm gal}$ galaxies at $d = 1$\,Mpc overestimates their rate. At $d = 1$\,Mpc, $d/d_{\rm br} = 1000\,{\rm kpc}/1.43\,{\rm kpc} = 699$, so a GP must have $(d/d_{\rm br})^{2} = 4.9\times10^{5}$ times the fluence of our brightest GP to arrive above $F_{\rm lim}$. By Equation~(\ref{eq:wait}), one emitter produces such a GP once every $T\,(4.9\times10^{5})^{\alpha_{\rm b}}$. With $T = 55.2$~hr, this wait is $5.8\times10^{5}$\,yr for $\alpha_{\rm b} = 1.4$. It is $5.5\times10^{9}$\,yr for $\alpha_{\rm b} = 2.1$, and $7.3\times10^{14}$\,yr for $\alpha_{\rm b} = 3.0$. The $N_{\rm GP} = 4.0\times10^{5}$ emitters together produce $N_{\rm GP}$ times as many detectable GPs as one emitter, so according to Equation~(\ref{eq:ndot}) $\dot N = 0.69$\,yr$^{-1}$, $7.2\times10^{-5}$\,yr$^{-1}$ and $5.5\times10^{-10}$\,yr$^{-1}$ for the three indices. 

We now estimate by how much the galaxies beyond 11\,Mpc add to this rate. For this estimate we assume that, averaged over large volumes, galaxies are spread uniformly in space. We fix their mean number density by the 869 galaxies within 11\,Mpc, which gives $n_{\rm gal} = 869/(4\pi/3\times11^{3}\,{\rm Mpc^{3}}) = 0.16$\,Mpc$^{-3}$. Beyond 11\,Mpc, a thin spherical shell at a distance $r$ and with thickness ${\rm d}r$, would contain $4\pi r^{2}\,n_{\rm gal}\,{\rm d}r$ galaxies. Each of these galaxies contributes fewer detectable GPs the farther away it is. Equation~(\ref{eq:ndot}) shows us that each galacy's contribution falls as $r^{-2\alpha_{\rm b}}$. Therefore, the rate of detectable GPs from within the shell is $r^{2}\times r^{-2\alpha_{\rm b}} = r^{2-2\alpha_{\rm b}}$. Adding up all shells between two distances $D_{1}$ and $D_{2}$ gives the rate from all galaxies in that range,
\begin{equation}
\dot N(D_{1} < r < D_{2}) \propto \int_{D_{1}}^{D_{2}} r^{2-2\alpha_{\rm b}}\,{\rm d}r \propto (D_{2}^{3-2\alpha_{\rm b}} - D_{1}^{3-2\alpha_{\rm b}}),
\label{eq:shells}
\end{equation}
for $\alpha_{\rm b} \neq 3/2$.

Equation~(\ref{eq:shells}) shows how the rate grows with distance. Galaxies between $D$ and $10D$ produce $10^{3-2\alpha_{\rm b}}$ times as many detectable GPs as galaxies between $D/10$ and $D$. This factor is 1.6, 0.063 and $10^{-3}$ for $\alpha_{\rm b} = 1.4$, 2.1 and 3.0. A tenfold step in distance increases the number of galaxies by $10^{3}$. From ten times farther, however, a GP must be $10^{2}$ times more energetic to arrive above $F_{\rm lim}$. From Equation~(\ref{eq:extrap}), we see that PSR~B1937+21 emits such GPs $10^{2\alpha_{\rm b}}$ times less often. For $\alpha_{\rm b} > 3/2$, the second effect wins, and the nearest galaxies dominate the total. For $\alpha_{\rm b} < 3/2$, the first effect wins, and distant galaxies add to the total. Even in the latter case, the total increases by a factor of only 1.6 per tenfold step for the flattest index.

For $\alpha_{\rm b} < 3/2$, Equation~(\ref{eq:shells}) grows without limit as $D_{2}$ increases. We therefore stop the sum at 5.4\,Gpc, the comoving distance of the most distant FRB known, at $z = 2.15$ \citep{Caleb2026-mf}. For $\alpha_{\rm b} = 1.4$, the exponent is $3 - 2\alpha_{\rm b} = 0.2$. With distances in Mpc, galaxies between 11\,Mpc and 5.4\,Gpc then produce, relative to those between 1 and 11\,Mpc,
\begin{equation}
\frac{5400^{0.2} - 11^{0.2}}{11^{0.2} - 1^{0.2}} \approx \frac{5.58 - 1.62}{1.62 - 1} \approx 6.4 ,
\label{eq:beyond}
\end{equation}
times as many detectable GPs. In the uniform distribution, the galaxies between 1 and 11\,Mpc are fewer than 869, and all of them lie farther than 1\,Mpc. Their rate is therefore below the 0.69\,yr$^{-1}$ that we found by placing all 869 galaxies at 1\,Mpc. Galaxies between 11\,Mpc and 5.4\,Gpc thus produce GPs at a rate less than $6.4\times0.69\approx 4.4$\,yr$^{-1}$. This upper limit is generous in another way as well. It does not account for the lower number of stars at earlier times and the attenuation of distant pulses by redshift, both of which lower the contribution of distant galaxies. All galaxies beyond the Local Group then have a rate of at most $0.69 + 4.4 \approx 5.1$\,yr$^{-1}$. This is $\sim 1.5\times10^{5}$ times fewer than the $7.7\times10^{5}$\,yr$^{-1}$ FRBs above $F_{\rm lim}$.

\subsection{The one-in-87 fraction in the Milky Way}
\label{app:milkyway}

The synthesis of \citet{Tabassum2025-ad} places $\sim 1000$ of the $40\,000$ MSPs beaming towards us within 3.5\,kpc of the Sun, the distance of PSR~B1937+21. If a fraction $f_{\rm GP} = 1/87$ of MSPs emitted GPs like those of PSR~B1937+21, about $1000/87 \approx 11.5$ of them would lie closer to the Sun than PSR~B1937+21. If MSPs are spread evenly over the Galactic disc around the Sun, their number within a distance $r$ grows as $r^{2}$, so the 87 nearest ones, among which we expect one emitter, lie within $3.5\,{\rm kpc}\times(87/1000)^{1/2} \approx 1.03$\,kpc. From a distance of 1.03\,kpc, an MSP like PSR~B1937+21 would appear $(3.5/1.03)^{2} \approx 11.5$ times brighter than PSR~B1937+21, both in terms of its mean flux density, which periodicity searches detect, and in terms of its GPs. PSR~B1937+21 emits GPs above $s_{\min} = 9$, the threshold of our fit, at $3.3$\,hr$^{-1}$, and from 1.03\,kpc each of these would arrive with $s \gtrsim 100$. GPs that are too faint for us to detect at 3.5\,kpc would also cross the detection limit, so one GP would arrive at least every $\sim 20$ minutes. A GP as bright as our brightest would have a fluence of $0.576~\jyms\times11.5 \approx 6.6$~\jyms, and would still arrive only about once per 55.2\,hr. If no such MSP lies closer than PSR~B1937+21, the expected number of emitters there cannot exceed 3.0 at 95\% confidence level and $f_{\rm GP}$ is at least $11.5/3.0 \approx 4$ times too high.

\subsection{Duty cycle of active episodes}
\label{app:duty}

From an MSP within 10\,kpc, the faintest burst of FRB~20200120E would arrive with $0.04~\jyms\times(3.6\,{\rm Mpc}/10\,{\rm kpc})^{2} = 5.2\times10^{6}$\,Jy\,$\mu$s, or $9.0\times10^{3}\,F_{\rm B}$, so we would detect every burst that FRB~20200120E has been seen to emit. This FRB's rate varies from none in most observations to about one per hour in its more active states, and reached 53 bursts in 40 minutes, or $\sim 80$\,hr$^{-1}$, during a storm \citep{Nimmo2023-cz}. We call a state with a rate $r \sim 1$\,hr$^{-1}$ active, and an uninterrupted stretch of time in that state an active episode. If an MSP spends a fraction $\delta$ of its time in active episodes much shorter than the time of a single observation, our total time, $T_{\rm tot} = 1700$\,hr, on 87 MSPs should contain on average $\delta\,T_{\rm tot}$ of activity and $\delta\,T_{\rm tot}\,r$ bursts. Detecting none requires, at 95\% confidence,
\begin{equation}
\delta \le \frac{3}{T_{\rm tot}\,r} = 1.8\times10^{-3}.
\label{eq:duty}
\end{equation}
For storms, with $r \sim 80$\,hr$^{-1}$, the limit falls to $2.2\times10^{-5}$. This limit is also highly sensitive to the assumed length of an active state and the length of a single observation. We observe most MSPs for about 30 minutes once a month. Equation~(\ref{eq:duty}) assumes episodes are much shorter than an observation, so that every observation contains a fraction $\delta$ of active time. If episodes last longer than an observation but less than a month, an observation is either full of an episode, with probability $\delta$, or it does not contain any amount of an episode. A 30\,min observation of an episode contains $\sim r \times 0.5\,{\rm hr} = 0.5$ bursts and detects at least one with probability $1 - e^{-0.5} = 0.39$. Each of our $T_{\rm tot}/0.5\,{\rm hr} \approx 3400$ observations then detect a burst with probability $0.39\,\delta$, since every episode ends before the next observation. Detecting none requires $3400\times0.39\,\delta \le 3$, or $\delta \le 2.3\times10^{-3}$ at 95\% confidence level. If episodes last longer than the time between GREENBURST's first and latest observation of an MSP, it is either active, with probability $\delta$, or not. An active MSP would have produced bursts during the hours we spent on it, so our non-detections require that none of the 87 MSPs be active. The probability of that happening is $(1-\delta)^{87}$. Requiring this to be at least 0.05 gives $\delta \le 1 - 0.05^{1/87} = 0.034$. MSPs observed for only a few minutes in total are weaker trials, so this limit loosens to a few percent. Episodes of intermediate length give intermediate limits.

\vspace{5mm}

\bibliography{paperpile,new}{}
\bibliographystyle{aasjournal}

\end{document}